\pdfoutput=1
\documentclass[aps,prx,reprint,twocolumn,superscriptaddress,longbibliography,floatfix]{revtex4-2}

\usepackage[utf8]{inputenc}
\usepackage[T1]{fontenc}
\usepackage{lmodern}
\usepackage{amsmath,amssymb,amsfonts,bm,mathtools}
\usepackage{graphicx}
\graphicspath{{figures/}}
\usepackage{booktabs}
\usepackage{xcolor}
\definecolor{arxivblue}{RGB}{24,78,119}
\usepackage{microtype}
\usepackage{xr-hyper}
\usepackage[
  colorlinks=true,
  linkcolor=arxivblue,
  citecolor=arxivblue,
  urlcolor=arxivblue,
  bookmarksnumbered=true,
  plainpages=false,
  pdfpagelabels=true
]{hyperref}

\newcommand{\dd}{\mathrm{d}}
\newcommand{\ee}{\mathrm{e}}
\newcommand{\ii}{\mathrm{i}}
\DeclareMathOperator{\wrap}{wrap}
\DeclareMathOperator{\atantwo}{atan2}
\DeclareMathOperator{\sinc}{sinc}
\DeclareMathOperator{\roundop}{round}
\renewcommand{\Re}{\operatorname{Re}}
\renewcommand{\Im}{\operatorname{Im}}

\newcommand{\figpanel}[1]{\textbf{#1}}
\newcommand{\statebold}[1]{\textbf{#1}}

\newcounter{siref}
\renewcommand{\thesiref}{\arabic{siref}}

\newenvironment{sireferences}{
  \begin{list}{}{
    \setlength{\labelwidth}{2.2em}
    \setlength{\labelsep}{0.5em}
    \setlength{\leftmargin}{2.7em}
    \setlength{\itemindent}{0pt}
    \setlength{\itemsep}{0.05em}
    \setlength{\parsep}{0pt}
    \small
  }
}{\end{list}}
\newcommand{\sibibitem}[1]{
  \refstepcounter{siref}
  \item[\textnormal{[S\thesiref]}]
  \label{sibib:#1}
}
\newcommand{\scite}[1]{[\hyperref[sibib:#1]{S\ref*{sibib:#1}}]}
\newcommand{\scitepair}[2]{[\hyperref[sibib:#1]{S\ref*{sibib:#1}}, \hyperref[sibib:#2]{S\ref*{sibib:#2}}]}
\newcommand{\sciterange}[2]{[\hyperref[sibib:#1]{S\ref*{sibib:#1}}--\hyperref[sibib:#2]{S\ref*{sibib:#2}}]}
\newcommand{\supnote}[2]{
  \par\refstepcounter{section}\setcounter{subsection}{0}
  \phantomsection\label{#1}
  \section*{Supplementary Note \thesection: #2}
}

\newcommand{\PaperTitle}{Programmable photonic simulation of gauge-frustrated chiral magnetism}
\newcommand{\SMTitle}{Supplementary Information for ``\PaperTitle''}

\newcommand{\affHUST}{School of Optical and Electronic Information, Huazhong University of Science and Technology, Wuhan 430074, China}
\newcommand{\affSJTU}{School of Physics and Astronomy, Shanghai Jiao Tong University, Shanghai 200240, China}
\newcommand{\affICB}{Universit\'e Bourgogne Europe, CNRS, Laboratoire Interdisciplinaire Carnot de Bourgogne ICB UMR 6303, 21000 Dijon, France}

\newcommand{\AuthorListPlain}{Maolin Wang$^{1}$, Hengyang Li$^{2,*}$, Haijun Zhou$^{1}$, Yunru Chen$^{1}$, Yingxiong Qin$^{1}$, Bertrand Kibler$^{3}$, and Gang Xu$^{1,\dagger}$}
\newcommand{\AffiliationPlain}{$^{1}$\affHUST\\ $^{2}$\affSJTU\\ $^{3}$\affICB}
\newcommand{\EmailPlain}{$^{*}$Corresponding author: Hengyang Li (\texttt{hengyangli@sjtu.edu.cn}); $^{\dagger}$Corresponding author: Gang Xu (\texttt{gang\_xu@hust.edu.cn})}

\newcommand{\RevtexAuthorBlock}{
  \author{Maolin Wang}
  \affiliation{\affHUST}
  \author{Hengyang Li}
  \email[Corresponding author: ]{hengyangli@sjtu.edu.cn}
  \affiliation{\affSJTU}
  \author{Haijun Zhou}
  \affiliation{\affHUST}
  \author{Yunru Chen}
  \affiliation{\affHUST}
  \author{Yingxiong Qin}
  \affiliation{\affHUST}
  \author{Bertrand Kibler}
  \affiliation{\affICB}
  \author{Gang Xu}
  \email[Corresponding author: ]{gang\_xu@hust.edu.cn}
  \affiliation{\affHUST}
}

\begin{document}

\let\origaddcontentsline\addcontentsline
\renewcommand{\addcontentsline}[3]{}

\title{\PaperTitle}
\RevtexAuthorBlock

\begin{abstract}
Chiral spin textures arise from competition among symmetric exchange, antisymmetric Dzyaloshinskii--Moriya (DM) interactions, and external magnetic fields. In solid-state magnets, these interactions are largely fixed by material properties, while independently programming chiral couplings and oriented vector fields under controlled thermal sampling remains challenging in artificial spin simulators. Here we demonstrate a room-temperature photonic spin lattice supporting programmable Hermitian complex couplings and an external field of tunable direction and amplitude. Both interactions are encoded optically by combining even- and odd-symmetry reciprocal-space extraction with phase-anchored differential readout. We also introduce a multiscale collective update algorithm that mitigates optical readout noise and crosses winding barriers for experimentally validated Boltzmann sampling. On a single two-dimensional lattice, varying the coupling phases as a synthetic $\mathrm{U}(1)$ gauge potential tunes helical pitch and flips handedness, whereas nonzero loop flux frustrates the spins and reverses net chirality. Extending into the strong-DM coplanar regime beyond natural magnets, we further reveal field-induced chiral solitons persisting metastably above the bulk critical field and their planar, vortex-mediated unwinding. These results establish a programmable photonic platform for investigating equilibrium and metastable phenomena in gauge-frustrated chiral magnetism.
\end{abstract}

\maketitle
\emergencystretch=1.5em

Gauge fields, geometric frustration, and symmetry breaking govern collective order and topological phase transitions across condensed-matter and statistical physics. In magnetic systems, broken inversion symmetry induces antisymmetric Dzyaloshinskii--Moriya (DM) interactions that compete with symmetric exchange to lift chiral degeneracy, stabilizing helices~\cite{dzyaloshinsky1958,moriya1960,dzyaloshinskii1965,bak1980}, as well as topological spin textures such as soliton lattices~\cite{togawa2012,togawa2016} and skyrmions~\cite{muhlbauer2009,nagaosa2013}. In a gauge-theoretic description, these chiral couplings act as a synthetic $\mathrm{U}(1)$ gauge potential on the lattice~\cite{aharonov1984,katsura2010,onose2010}, connecting chiral magnetic order, loop-flux-induced geometric frustration, and field-driven symmetry breaking. In solid-state magnets, however, crystal symmetry and spin--orbit coupling fix the strength, orientation, and range of the microscopic interactions. These material-dependent constraints often limit access to the strong-DM regime and make continuous, independent tuning across competing interaction regimes difficult within a single system.

Realizing gauge-coupled continuous spins under an oriented vector field at finite temperature also remains challenging on artificial spin platforms. Cold-atom, polaritonic, and superconducting platforms~\cite{struck2011,berloff2017,king2018} offer complementary capabilities but face platform-specific constraints on operating conditions, interaction programmability, and thermal control. Room-temperature photonic simulators~\cite{marandi2014,inagaki2016,mcmahon2016,nixon2013,parto2020,mahler2025,pierangeli2019,fang2021,sun2022,luo2023,sakabe2023,ouyang2024,feng2025,veraldi2025,yu2024,sun2025} exploit optical parallelism for programmable spin coupling, but existing architectures face distinct limitations. Driven--dissipative coherent Ising machines and coupled laser arrays~\cite{marandi2014,inagaki2016,mcmahon2016,nixon2013,parto2020,mahler2025} typically rely on non-equilibrium gain--loss dynamics rather than explicit canonical sampling. Achieving independently prescribed thermal statistics and oriented vector-field interactions therefore requires additional control mechanisms. Existing spatial light modulator (SLM) feedback processors~\cite{pierangeli2019,fang2021,sun2022,luo2023,sakabe2023,ouyang2024,feng2025,veraldi2025,yu2024,sun2025} support iterative spin updates, but many implementations focus on real symmetric couplings or intensity-based readout without an independent phase reference. Optical readout noise and winding barriers further complicate low-temperature sampling.

Here we realize a room-temperature photonic simulator for controlled Boltzmann sampling of gauge-coupled chiral magnetism. In a single $2f$ optical setup, continuous-phase encoding and asymmetric Fourier projection evaluate Hermitian complex-coupling energies, while phase-anchored differential readout fixes an absolute phase reference for an arbitrary in-plane vector field. We further develop a multiscale quadrature heat-bath and phase-slip (QHPS) algorithm that satisfies detailed balance in the limit of exact energy evaluation and preserves target thermal statistics under optical noise. Together, these optical and algorithmic advances lift both the material constraints of solid-state magnets and the real-coupling or non-equilibrium limits of existing artificial simulators, turning photonic spin lattices into quantitative testbeds for equilibrium and metastable chiral magnetism.

\begin{figure*}[t]
\centering
\includegraphics[width=0.78\textwidth,trim=12pt 8pt 14pt 16pt,clip]{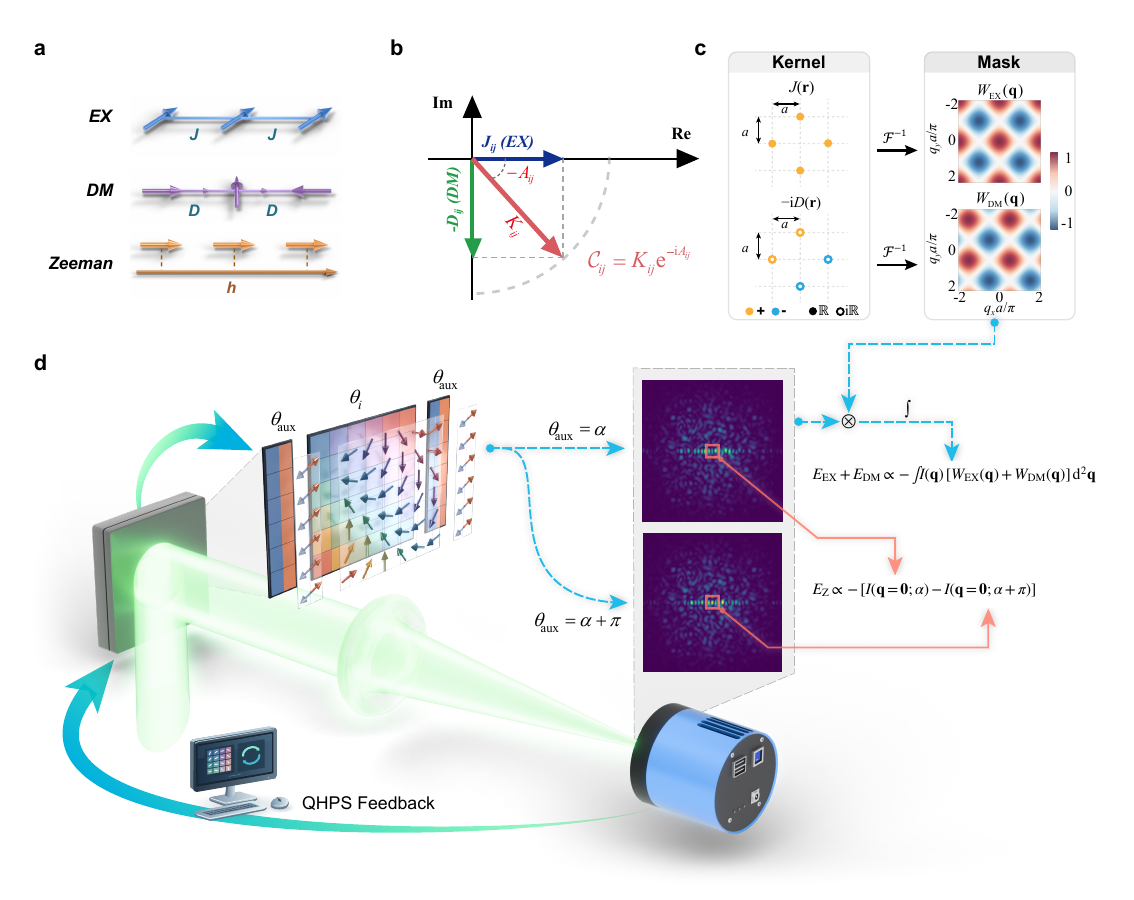}
\caption{\textbf{Fourier-optical gauge-coupling model and phase-anchored differential readout architecture.} \figpanel{a}, Schematic of symmetric exchange, out-of-plane DM, and in-plane Zeeman interactions in a two-dimensional planar spin lattice. \figpanel{b}, Complex-plane representation of the Hermitian coupling phasor $\mathcal{C}_{ij} = K_{ij}\ee^{-\ii A_{ij}}$ (bond stiffness $K_{ij}$ and synthetic $\mathrm{U}(1)$ gauge phase $A_{ij}$). \figpanel{c}, An inverse Fourier transform maps the real-space even and odd coupling kernels onto the real-valued reciprocal-space masks $W_{\mathrm{EX}}$ and $W_{\mathrm{DM}}$, respectively. \figpanel{d}, $2f$ Fourier-optical processor and closed-loop annealing setup consisting of SLM phase encoding, Fourier-lens diffraction, and camera acquisition. The central spin array and two flanking auxiliary reference strips ($\theta_{\mathrm{aux}} \in \{\alpha, \alpha+\pi\}$), separated by isolation bands, diffract onto the focal plane, where mask-weighted integration and two-frame subtraction near zero spatial frequency yield all three energy terms.}
\label{fig:fig1}
\end{figure*}

\section*{Fourier-optical gauge coupling and multiscale quadrature annealing}

On a two-dimensional square lattice of $N = N_x N_y$ continuous spins with open boundary conditions, the planar spin at site $i$ is represented by a phase angle $\theta_i \in (-\pi, \pi]$ or a complex phasor $s_i = \ee^{\ii\theta_i}$. Symmetric exchange $J_{ij}$, out-of-plane DM interactions $\mathbf{D}_{ij} = D_{ij}\hat{\mathbf{z}}$, and an in-plane vector field $\mathbf{h} = h(\cos\alpha, \sin\alpha)^{\mathsf{T}}$ define the target Hamiltonian (Fig.~\ref{fig:fig1}\figpanel{a}):
\begin{equation}
\label{eq:main1}
\begin{aligned}
\mathcal{H} &= -\sum_{i<j}\bigl[J_{ij}\,\mathbf{S}_i\cdot\mathbf{S}_j + \mathbf{D}_{ij}\cdot(\mathbf{S}_i\times\mathbf{S}_j)\bigr] - \mathbf{h}\cdot\sum_{i=1}^{N}\mathbf{S}_i \\
            &= -\frac{1}{2}\sum_{i\neq j} s_i^*\,\mathcal{C}_{ij}\,s_j - \Re\!\left(h\ee^{-\ii\alpha}\sum_{i=1}^{N} s_i\right) \\
            &= -\sum_{i<j} K_{ij}\cos(\Delta\theta_{ij} - A_{ij}) - h\sum_{i=1}^{N}\cos(\theta_i - \alpha).
\end{aligned}
\end{equation}
Here, the sum over $i < j$ counts each spin pair once, with $\Delta\theta_{ij} = \theta_j - \theta_i$, $J_{ji} = J_{ij}$, and $D_{ji} = -D_{ij}$. In the Hermitian coupling matrix with elements $\mathcal{C}_{ij} = J_{ij} - \ii D_{ij} = K_{ij}\ee^{-\ii A_{ij}}$, the modulus $K_{ij} = \sqrt{J_{ij}^2 + D_{ij}^2}$ sets the bond stiffness and the phase factor $\ee^{-\ii A_{ij}}$ encodes the synthetic $\mathrm{U}(1)$ gauge potential (bond gauge phase) $A_{ij} = \atantwo(D_{ij}, J_{ij})$ (Fig.~\ref{fig:fig1}\figpanel{b}).

\begin{figure*}[t]
\centering
\includegraphics[width=0.76\textwidth,trim=4pt 5pt 4pt 4pt,clip]{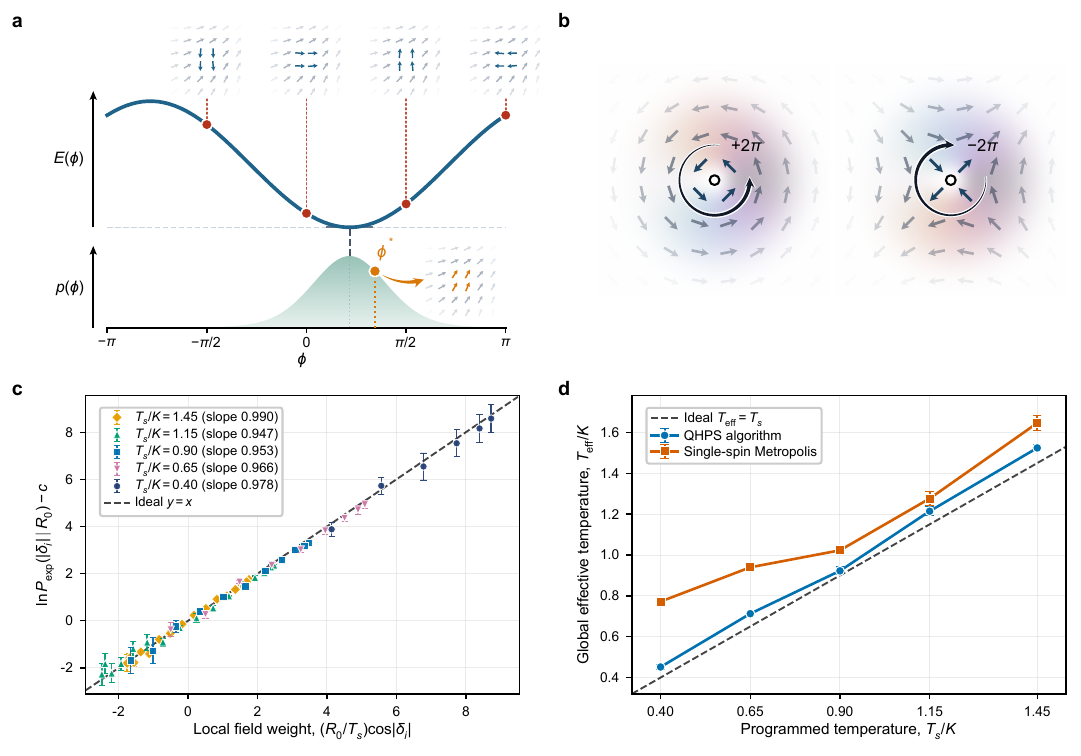}
\caption{\textbf{QHPS algorithm and finite-temperature Boltzmann sampling verification.} \figpanel{a}, Quadrature block heat-bath update: four optical probes ($\phi \in \{-\pi/2, 0, \pi/2, \pi\}$) reconstruct the conditional energy curve $E(\phi)$ for rejection-free sampling of a block rotation $\phi^*$ from $p(\phi)$. \figpanel{b}, Reversible quantized $\pm 2\pi$ vortex--antivortex phase-slip proposals. \figpanel{c}, Hardware DLR equilibrium test on a $20 \times 20$ lattice ($D/J = \tan(\pi/5)$, $h/J = 0.50$, $\alpha = -\pi/4$) across $T_s/K = 0.40\text{--}1.45$. For spins experiencing a local field near $R_0$, $\ln P_{\mathrm{exp}}(\lvert\delta_i\rvert \mid R_0) - c$ versus $(R_0/T_s)\cos\lvert\delta_i\rvert$ collapses onto $y = x$ (dashed). \figpanel{d}, Global effective temperature $T_{\mathrm{eff}}/K$ inferred from the mean energy versus $T_s/K$ for QHPS and single-spin Metropolis on the same hardware (dashed line, $T_{\mathrm{eff}} = T_s$). Error bars denote standard errors.}
\label{fig:fig2}
\end{figure*}

To evaluate the two-body energies optically in parallel, we encode the spin phasors $s_i = \ee^{\ii\theta_i}$ onto a phase-only SLM (Supplementary Fig.~\ref{fig:s1}). Continuous-phase encoding generally produces an inversion-asymmetric diffraction intensity $I(\mathbf{q})$, whose even and odd components encode symmetric exchange and antisymmetric DM correlations, respectively. The inverse Fourier transforms of the corresponding real-space coupling kernels yield real-valued reciprocal-space masks $W_{\mathrm{EX}}(\mathbf{q})$ and $W_{\mathrm{DM}}(\mathbf{q})$ (Fig.~\ref{fig:fig1}\figpanel{c}). After compensating for the single-pixel diffraction envelope, integrating $I(\mathbf{q})$ against the composite mask extracts the total pairwise interaction energy in parallel. Updating these digital masks therefore directly programs the coupling strength, gauge phase, and interaction range (Supplementary Note~\ref{sec:s2}).

Because spin diffraction alone is invariant under global phase shifts, it cannot resolve absolute spin orientation. We therefore flank the spin array with auxiliary reference strips of phase $\theta_{\mathrm{aux}}$, separated by zero-amplitude isolation bands wider than the maximum coupling range (Fig.~\ref{fig:fig1}\figpanel{d}). In this geometry, the reference beam interferes with the spin field near zero spatial frequency without perturbing pairwise readout. Subtracting two exposures near $\mathbf{q} = \mathbf{0}$, recorded at $\theta_{\mathrm{aux}} = \alpha$ and $\alpha + \pi$, cancels the constant background and isolates the Zeeman energy $E_{\mathrm{Z}}$. Unlike ``ghost-spin'' schemes that mix external fields into pairwise couplings, this decoupled geometry allows the field amplitude and angle to be tuned without recalibrating the coupling matrix (Supplementary Note~\ref{sec:s3}). Two exposures (or one at zero field) thus yield all three Hamiltonian terms:
{\setlength{\abovedisplayskip}{5pt}\setlength{\belowdisplayskip}{5pt}
\begin{equation}
\label{eq:main2}
\begin{aligned}
E_{\mathrm{EX}} + E_{\mathrm{DM}} &= -\sum_{i<j} K_{ij}\cos(\Delta\theta_{ij} - A_{ij}) \\[-3pt]
&\propto -\int I(\mathbf{q})\bigl[W_{\mathrm{EX}}(\mathbf{q}) + W_{\mathrm{DM}}(\mathbf{q})\bigr]\,\dd^2\mathbf{q}, \\[-3pt]
E_{\mathrm{Z}} &= -h\sum_{i=1}^{N}\cos(\theta_i - \alpha) \\[-3pt]
&\propto -\bigl[I(\mathbf{q}=\mathbf{0}; \alpha) - I(\mathbf{q}=\mathbf{0}; \alpha+\pi)\bigr].
\end{aligned}
\end{equation}}
Out-of-sample benchmarks demonstrate highly linear readout of all three energy contributions ($R^2 > 0.9997$), with full-scale relative root-mean-square errors of $0.15\%$, $0.17\%$, and $0.37\%$ for exchange, DM, and Zeeman energies, respectively (Supplementary Note~\ref{sec:s4}).

With optical energy readout in place, guiding the system toward thermal equilibrium under hardware noise poses a second challenge. In the low-temperature ordered regime, conventional Metropolis--Hastings updates face a fundamental dilemma on noisy optical hardware, even with multiscale proposals or step-size decay. Small moves yield energy changes drowned in readout noise, raising the effective temperature ($T_{\mathrm{eff}} > T$). Larger blind perturbations instead trigger an exponential collapse of the acceptance rate ($\propto \ee^{-\Delta E/T}$) that freezes the Markov chain, while energetic barriers of extended spin textures hinder local equilibration. To address both bottlenecks, the QHPS feedback loop combines multiscale subblock heat-bath rotations with reversible vortex phase slips (Fig.~\ref{fig:fig2}\figpanel{a,b}; Supplementary Note~\ref{sec:s5}). Rotating all spins inside a randomly chosen square subblock by a common angle $\phi$ alters only boundary-crossing bonds and interior Zeeman terms, yielding an exact single-harmonic energy law:
\begin{equation}
\label{eq:main3}
E(\phi) = E_0 + E_{\mathrm{c}}\cos\phi + E_{\mathrm{s}}\sin\phi.
\end{equation}

\begin{figure*}[t]
\centering
\includegraphics[width=0.84\textwidth,trim=4pt 6pt 20pt 5pt,clip]{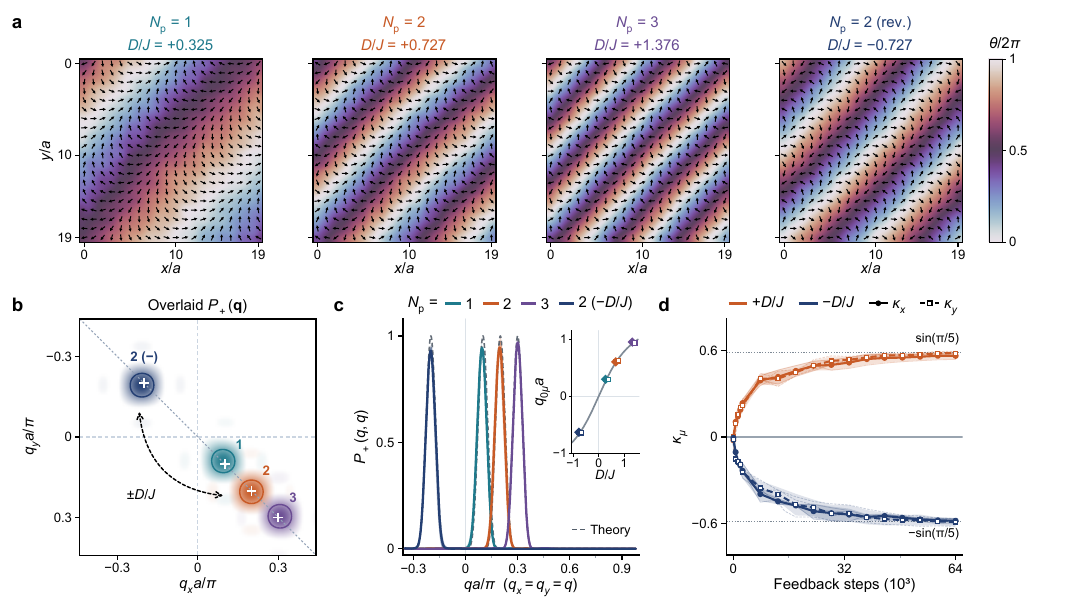}
\caption{\textbf{Programmable period control and handedness reversal of chiral helices at zero field.} \figpanel{a}, Representative defect-free final configurations of the $20\times 20$ open-boundary array annealed to $T/J = 0.005$ for $N_{\mathrm{p}} = 1, 2, 3$ and reversed-handedness $N_{\mathrm{p}} = 2$. \figpanel{b}, Overlaid complex-phasor power spectra $P_+(\mathbf{q})$ of the four final states (with the vertical axis $q_y$ increasing downward, matching the $y$ axis in~\figpanel{a}). Solid lines mark $P_+ = 0.5$ contours, white crosses indicate the theoretical wavevectors $\mathbf{q}_0$, and the dashed double-headed arrow denotes handedness reversal under $D/J \to -D/J$. \figpanel{c}, One-dimensional diagonal power-spectrum profiles $P_+(q, q)$ compared with the parameter-free finite-size analytical solution. The inset compares the measured peak components $q_{0x}a$ (filled diamonds) and $q_{0y}a$ (open squares, slightly offset) with the theoretical curve $\atantwo(D, J)$ ($J > 0$). \figpanel{d}, Annealing evolution of the axial chiral order parameters $\kappa_\mu$ ($\mu \in \{x, y\}$) versus feedback steps for the two opposite-handedness $N_{\mathrm{p}} = 2$ runs. In~\figpanel{c},\figpanel{d}, solid lines and shaded bands represent the mean $\pm\ \mathrm{s.d.}$ over $n = 3$ independent runs, and faint lines show individual runs.}
\label{fig:fig3}
\end{figure*}

Four quadrature optical measurements reconstruct the full $2\pi$ energy curve for rejection-free Boltzmann sampling at target temperature $T$ (Fig.~\ref{fig:fig2}\figpanel{a}), amplifying the coherent signal-to-noise ratio above readout noise on large blocks while refining local phases on small blocks. To overcome global winding barriers, symmetric $\pm 2\pi$ vortex phase slips are proposed and tested via the Metropolis rule, enabling barrier crossing as verified in phase-slip ablation (Fig.~\ref{fig:fig2}\figpanel{b}; Supplementary Fig.~\ref{fig:s5}). Both updates preserve detailed balance for exact energy evaluations and improve thermal equilibration on noisy optical hardware.

To move photonic spin simulation beyond ground-state search, QHPS introduces temperature as an independently programmable thermodynamic parameter. We validate Boltzmann sampling directly on hardware at both the local and global levels across five target temperatures $T_s/K = 0.40\text{--}1.45$. Locally, under the Dobrushin--Lanford--Ruelle (DLR) equilibrium condition, each spin obeys $P(\delta_i \mid R_i) \propto \exp[(R_i/T_s)\cos\delta_i]$, where $R_i$ is the local effective field strength and $\delta_i$ is the spin angle relative to that field; the measured conditional distributions collapse onto this unit-slope Boltzmann scaling across all five temperatures (Fig.~\ref{fig:fig2}\figpanel{c}). Globally, the effective temperature $T_{\mathrm{eff}}$ inferred independently from the mean energy tracks $T_s$ across the full range, whereas conventional single-spin Metropolis on the same hardware suffers pronounced noise-induced heating, especially at low temperatures (Fig.~\ref{fig:fig2}\figpanel{d}). Across the five temperatures, multiscale heat-bath updates reduce the mean absolute temperature deviation by $75\%$, with the largest gain in the low-temperature ordered regime. Together, these local and global checks establish programmable control over finite-temperature spin statistics on the photonic lattice.

\section*{Control of chiral-helix period and handedness}

\begin{figure*}[t]
\centering
\includegraphics[width=0.88\textwidth,trim=4pt 9pt 6pt 0pt,clip]{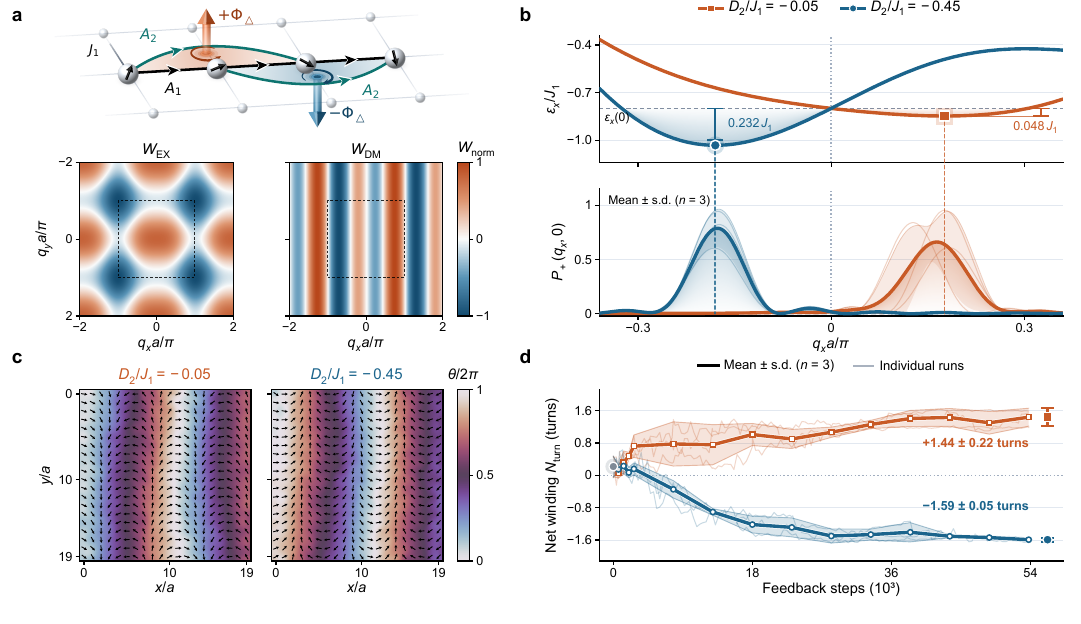}
\caption{\textbf{Geometric frustration under nonzero gauge flux and chirality reversal driven by competing couplings.} \figpanel{a}, Top: schematic mapping a two-dimensional square-lattice row with nearest-neighbor ($A_1$) and axial next-nearest-neighbor ($A_2$) complex couplings along $x$ (and exchange $J_1$ along $y$) onto an equivalent zigzag chain of triangular plaquettes enclosing staggered gauge fluxes $\pm\Phi_\triangle$. Bottom: normalized masks $W_{\mathrm{EX}}$ and $W_{\mathrm{DM}}$ ($D_2/J_1 = -0.45$; $W_{\mathrm{norm}}$, peak-normalized weight; dashed boxes, first Brillouin zone). \figpanel{b}, Dispersion $\varepsilon_x(q_x)/J_1$ and measured spectra $P_+(q_x, 0)$ for $D_2/J_1 = -0.05$ and $-0.45$ ($D_1/J_1 = +0.25$, $J_2/J_1 = -0.20$, $n = 3$ paired runs); dashed line marks $\varepsilon_x(0)$ and shaded regions mark well depths ($0.232\,J_1$ and $0.048\,J_1$). \figpanel{c}, Representative defect-free final configurations of opposite handedness. \figpanel{d}, Row-averaged winding number $N_{\mathrm{turn}}$ along $x$ during paired runs from identical random initial states (gray circles). In~\figpanel{b},\figpanel{d}, solid lines and shaded bands show the mean $\pm\ \mathrm{s.d.}$ ($n = 3$), and faint lines show individual runs.}
\label{fig:fig4}
\end{figure*}

At the microscopic scale, the synthetic gauge phase $A = \atantwo(D, J)$ along each positive-axis nearest-neighbor bond sets the preferred relative spin twist, allowing continuous control over chiral magnetic order. At zero external field ($h = 0$) on a $20\times 20$ open-boundary spin lattice (lattice constant $a$), uniform, isotropic nearest-neighbor complex couplings make all bond twists mutually compatible. The ground state is therefore a single-wavevector chiral helix $\theta_i = \mathbf{q}_0\cdot\mathbf{r}_i + \theta_0$ whose wavevector and handedness are set directly by the gauge phase:
\begin{equation}
\label{eq:main4}
q_{0x}a = q_{0y}a = \atantwo(D, J).
\end{equation}

During zero-field QHPS annealing from random initial states, local helical domains nucleate and expand as the temperature decreases, accompanied by pairwise vortex--antivortex annihilation ($N_{\mathrm{def}} \to 0$). The lattice reliably relaxes into a single-domain, defect-free chiral helix (Supplementary Fig.~\ref{fig:s6}\figpanel{a}).

With the optical setup fixed, varying the magnitude and sign of $D/J$ in the reciprocal-space mask tunes both the handedness and the number of helical periods $N_{\mathrm{p}}$ along $x$ and $y$ (Fig.~\ref{fig:fig3}\figpanel{a}). Choosing $D/J = \tan(N_{\mathrm{p}}\pi/10)$ for $N_{\mathrm{p}} = 1, 2, 3$ sets nominal helical periods of $20a$, $10a$, and $20a/3$ across the array (values labeled in Fig.~\ref{fig:fig3}\figpanel{a}), and inverting the sign of $D/J$ at $N_{\mathrm{p}} = 2$ reverses the helical chirality.

Figure~\ref{fig:fig3}\figpanel{b} overlays the complex-phasor power spectra $P_+(\mathbf{q}) = N^{-2}\lvert\sum_j s_j\ee^{-\ii\mathbf{q}\cdot\mathbf{r}_j}\rvert^2$ for all four final states in the same Brillouin zone (individual maps are shown in Supplementary Fig.~\ref{fig:s6}\figpanel{b}). The spectral peaks shift with $N_{\mathrm{p}}$ and invert through the origin upon chirality reversal. Across all four coupling settings, the diagonal spectral profiles agree with the parameter-free finite-lattice analytical diffraction solution, and the measured wavevectors match Eq.~\eqref{eq:main4} (Fig.~\ref{fig:fig3}\figpanel{c}). All final states are free of vortex defects, with single-peak coherence $P_{\max} \approx 0.95\text{--}0.99$ and mean wavevector deviations $\Delta q\,a$ of $0.010\text{--}0.033$ (Supplementary Fig.~\ref{fig:s6}\figpanel{c}).

Meanwhile, increasing $\lvert D\rvert/J$ from $N_{\mathrm{p}} = 1$ to $3$ raises the bond stiffness $K$ from $1.05\,J$ to $1.70\,J$, deepening the pairwise cosine potential well to suppress phase fluctuations and increase peak coherence (Fig.~\ref{fig:fig3}\figpanel{c} and Supplementary Fig.~\ref{fig:s6}\figpanel{c}). To track chirality buildup during annealing, we define the chiral order parameter along axis $\mu \in \{x, y\}$ as the nearest-neighbor bond average $\kappa_\mu = \langle\sin(\theta_{i+\hat{\mathbf{e}}_\mu} - \theta_i)\rangle$, whose sign distinguishes opposite handedness. As shown in Fig.~\ref{fig:fig3}\figpanel{d}, in the two opposite-handedness $N_{\mathrm{p}} = 2$ runs, both $\kappa_x$ and $\kappa_y$ start near zero in the disordered initial state and branch symmetrically toward the theoretical values $\pm\sin(\pi/5)$.

\section*{Nonzero loop flux and chirality reversal}

Beyond nearest-neighbor couplings, extending complex interactions across multiple length scales introduces nonzero gauge flux through closed lattice loops. For translation-invariant nearest-neighbor couplings alone, directed gauge phases cancel around every elementary square ($\Phi_\square = A_x + A_y - A_x - A_y = 0$), so the gauge transformation $\tilde{\theta}_i = \theta_i - \mathbf{q}_0\cdot\mathbf{r}_i$ maps the lattice onto an unfrustrated ferromagnetic XY model. By contrast, closing loops with bonds of unequal range produces a gauge-invariant nonzero loop flux that induces irreducible geometric frustration at zero field.

We therefore add second-harmonic components $\cos(2q_x a)$ and $\sin(2q_x a)$ to the reciprocal-space masks. This introduces axial next-nearest-neighbor complex couplings $(J_2, D_2)$ (spacing $2a$) alongside nearest-neighbor couplings $(J_1, D_1)$ along $x$, while retaining $J_1$ along $y$ (Fig.~\ref{fig:fig4}\figpanel{a}). Along each $x$-axis row, nearest- and next-nearest-neighbor bonds form an effective zigzag chain of three-bond triangular loops $i \to \allowbreak i+\hat{\mathbf{e}}_x \to \allowbreak i+2\hat{\mathbf{e}}_x \to \allowbreak i$. Each loop encloses a gauge flux $\Phi_\triangle = \wrap(2A_1 - A_2) \in (-\pi, \pi]$ ($A_r = \atantwo(D_r, J_r)$), with fluxes alternating as $\pm\Phi_\triangle$ across adjacent triangles. Because lattice phase differences around any closed loop sum to $0 \pmod{2\pi}$, a nonzero flux ($\Phi_\triangle \neq 0$) prevents all three bonds from simultaneously minimizing their energy and generates geometric frustration at zero field.

The bulk energy dispersion of a helical state propagating along the $x$ axis is
\begin{equation}
\label{eq:main5}
\begin{aligned}
\varepsilon_x(q_x) &= -J_1\cos(q_x a) - D_1\sin(q_x a) \\
                   &\quad - J_2\cos(2q_x a) - D_2\sin(2q_x a).
\end{aligned}
\end{equation}
For $q_x a \ll 1$, expanding Eq.~\eqref{eq:main5} yields an effective chiral bias $D_{\mathrm{eff}} = D_1 + 2D_2$ and an effective long-wavelength spin stiffness $J_{\mathrm{eff}} = J_1 + 4J_2$. For $J_{\mathrm{eff}} > 0$, the local reversal threshold near $q_x = 0$ occurs at $D_{2\mathrm{c}} = -D_1/2$ (Supplementary Note~\ref{sec:s6}).

To capture the transition across this threshold experimentally, we fix $D_1/J_1 = +0.25$ and antiferromagnetic $J_2/J_1 = -0.20$ ($J_{\mathrm{eff}}/J_1 = +0.20 > 0$). Choosing $D_2/J_1 = -0.05$ and $-0.45$ on opposite sides of $D_{2\mathrm{c}}$ (loop fluxes $\Phi_\triangle/\pi = -0.922$ and $+0.789$), we run paired zero-field QHPS annealing from identical random initial states. For the two coupling settings on opposite sides of the predicted threshold, the measured spectral peaks $P_+(q_x, 0)$ lie near the corresponding dispersion minima at positive and negative $q_x$ (Fig.~\ref{fig:fig4}\figpanel{b}), reversing the real-space stripe handedness (Fig.~\ref{fig:fig4}\figpanel{c}). Correspondingly, the row-averaged winding number $N_{\mathrm{turn}}$ along $x$ branches from the same near-zero initial value to $+1.44 \pm 0.22$ and $-1.59 \pm 0.05$ turns (Fig.~\ref{fig:fig4}\figpanel{d}). This fourfold contrast in run-to-run standard deviation directly reflects the asymmetry of the energy landscape. The dispersion well at $D_2/J_1 = -0.45$ is nearly five times deeper than at $D_2/J_1 = -0.05$, which strongly suppresses thermal fluctuations in both the spectral profile and the winding number (Fig.~\ref{fig:fig4}\figpanel{b,d}).

\begin{figure*}[t]
\centering
\includegraphics[width=0.96\textwidth,trim=4pt 9pt 10pt 2pt,clip]{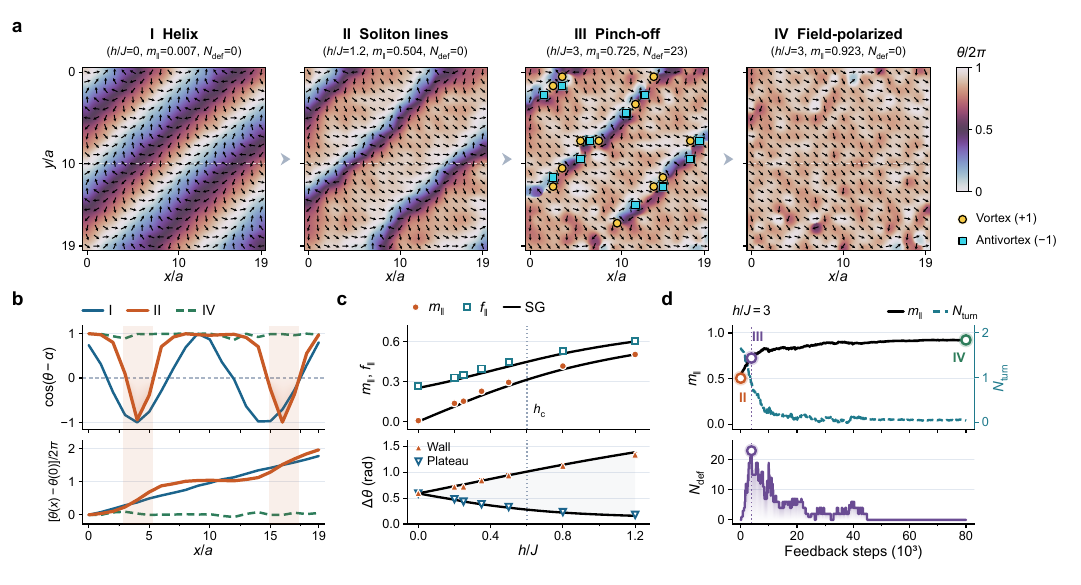}
\caption{\textbf{Field-driven formation of coplanar $2\pi$ chiral soliton lines and vortex-mediated unwinding at high field.} \figpanel{a}, Four-stage spin configurations of the $20\times 20$ lattice ($D/J = \tan(\pi/5)$, $\alpha = -\pi/4$): zero-field two-period helix (\statebold{I}), coplanar $2\pi$ soliton lines at $h/J = 1.2$ (\statebold{II}), and, at $h/J = 3$, intermediate pinch-off (\statebold{III}) and field-polarized (\statebold{IV}) states. \figpanel{b}, Projection $\cos(\theta - \alpha)$ (top) and unwrapped phase $[\theta(x) - \theta(0)]/2\pi$ (bottom) along $y/a = 10$ for states~\statebold{I}, \statebold{II}, and~\statebold{IV}; orange shading marks the antiparallel soliton cores ($\cos(\theta - \alpha) < 0$) in state~\statebold{II}. \figpanel{c}, Parameter-free comparison with sine--Gordon (SG) theory across $h/J = 0 \to 1.2$ (dotted lines, bulk critical field $h_{\mathrm{c}}$). Top: $m_\parallel$ and aligned fraction $f_\parallel$ ($\cos(\theta_i - \alpha) > 0.7$) for vortex-free final states. Bottom: mean nearest-neighbor phase gradient $\Delta\theta$ in soliton cores (Wall, $\lvert\theta - \alpha\rvert \ge 7\pi/8$) and plateaus (Plateau, $\lvert\theta - \alpha\rvert \le \pi/8$) versus SG first-integral curves. \figpanel{d}, Unwinding at $h/J = 3$ from state~\statebold{II}: evolution of $m_\parallel$ and $N_{\mathrm{turn}}$ (top) and defect count $N_{\mathrm{def}}$ (bottom); dotted line marks state~\statebold{III}.}
\label{fig:fig5}
\end{figure*}

\section*{Field-driven chiral solitons and topological unwinding}

Introducing an in-plane Zeeman field ($h > 0$) explicitly breaks global $\mathrm{U}(1)$ rotational symmetry and anchors absolute spin orientation in space, driving nonlinear competition between field alignment and DM-induced chiral twisting. We apply this field to the $D/J = \tan(\pi/5)$ two-dimensional chiral helix, with angular field control verified in Supplementary Note~\ref{sec:s7} and Supplementary Fig.~\ref{fig:s7}. Even at $h/J = 1.2$, both the measured field-aligned magnetization $m_\parallel = N^{-1}\sum_i \cos(\theta_i - \alpha)$ and the aligned spin fraction $f_\parallel$ remain well below saturation in the vortex-free state. Polarization therefore develops through inhomogeneous reshaping of the chiral texture rather than uniform canting (Fig.~\ref{fig:fig5}\figpanel{a,c}).

This coplanar regime differs qualitatively from standard solid-state chiral magnets. Both interfacial N\'eel-type textures and Bloch-type helices in natural solids such as $\mathrm{Cr}_{1/3}\mathrm{NbS}_2$ (where spins rotate perpendicular to the propagation vector~\cite{togawa2012,togawa2016}) rely on an out-of-plane spin component $S_z$. Although out-of-plane DM couplings have recently been realized in low-symmetry ultrathin films~\cite{niu2024}, those materials lie in the weak-DM limit ($\lvert D\rvert/J \ll 1$). Here, our photonic lattice accesses strong out-of-plane DM coupling ($\lvert D\rvert/J \sim 1$) with strictly coplanar spins ($S_z = 0$). With site-resolved SLM phase readout, this strictly coplanar ($S_z = 0$) strong-DM geometry provides direct site-by-site access to field-driven chiral solitons and purely planar topological unwinding.

Along the helix propagation coordinate $\xi$, the long-wavelength continuum free energy of Eq.~\eqref{eq:main1} takes the form $\mathcal{F} \propto \int [\tfrac{1}{2}K(\partial_\xi\theta - q_0)^2 - h\cos(\theta - \alpha)]\,\dd\xi$, with bond stiffness $K$ and zero-field wavevector $q_0 = \lvert\mathbf{q}_0\rvert$ fixed directly by the microscopic Hamiltonian. Varying $\mathcal{F}$ yields the one-dimensional sine--Gordon equation and its first integral~\cite{dzyaloshinskii1965,togawa2012,togawa2016}:
\begin{equation}
\label{eq:main6}
\begin{aligned}
&K\,\partial_\xi^2\theta = h\sin(\theta - \alpha), \\
&\frac{1}{2}K(\partial_\xi\theta)^2 + h\cos(\theta - \alpha) = C,
\end{aligned}
\end{equation}
where the integration constant $C$ is set by the measured mean winding number without free fitting parameters (Supplementary Note~\ref{sec:s8}).

As $h/J$ increases to $1.2$, the zero-field two-period helix (state~\statebold{I}) reshapes continuously into state~\statebold{II} without nucleating vortices (Fig.~\ref{fig:fig5}\figpanel{a,b}). Field-aligned domains expand broadly while antiparallel spins compress into two parallel soliton lines only $2\text{--}3$ lattice spacings wide, converting the uniform phase ramp into wide aligned plateaus separated by sharp $2\pi$ steps. Whereas three-dimensional spins can unwind smoothly by canting out of plane, strict coplanarity ($S_z = 0$) eliminates this relaxation channel. Locally in the bulk, removing a $2\pi$ soliton line without leaving the spin plane requires crossing a finite discrete-lattice phase-slip barrier to nucleate vortex--antivortex pairs. Although the open boundaries of our finite lattice in principle permit winding to escape through the edges, expelling extended soliton lines requires slow, coherent collective spin rearrangements across the array. As a result, the lattice remains kinetically stabilized on the vortex-free two-soliton metastable branch even at twice the bulk critical field ($h_{\mathrm{c}} \approx 0.602\,J$). Across this range, the measured $m_\parallel$ and $f_\parallel$ closely follow the parameter-free sine--Gordon curves (Fig.~\ref{fig:fig5}\figpanel{c}, top). At the microscopic scale, the nearest-neighbor phase gradients in the soliton cores and on the plateaus diverge with field, reaching a more than sevenfold contrast at $h/J = 1.2$ ($\sim 1.34\ \mathrm{rad}$ versus $\sim 0.18\ \mathrm{rad}$; Fig.~\ref{fig:fig5}\figpanel{c}, bottom). Thus, the continuum first-integral relation holds quantitatively even when strong DM coupling compresses the solitons to nearly the lattice scale.

Raising the field further from state~\statebold{II} to $h/J = 3$ overcomes the bulk phase-slip barrier, driving the lattice to unwind by breaking phase continuity locally (Fig.~\ref{fig:fig5}\figpanel{a,d} and Supplementary Fig.~\ref{fig:s8}). During annealing, vortex--antivortex pairs nucleate inside the high-energy antiparallel soliton cores, pinching off the continuous soliton lines into finite segments terminated by vortices and antivortices. At this pinch-off stage (state~\statebold{III}), the defect count peaks at $N_{\mathrm{def}} = 23$ while the mean winding number drops by half. Subsequent defect clearing proceeds in two distinct stages (Fig.~\ref{fig:fig5}\figpanel{d}, bottom). Initially, the bounding vortices approach one another and annihilate, accompanied by a sharp drop in winding driven by an effective soliton-line tension. The remaining defects clear more gradually due to discrete-lattice pinning until all defects vanish ($N_{\mathrm{def}} = 0$), leaving the defect-free, field-polarized state~\statebold{IV} (Fig.~\ref{fig:fig5}\figpanel{a,b}).

\section*{Discussion}

Unifying complex gauge couplings, oriented external fields, and controlled thermal statistics within one continuous-spin photonic lattice rests on two design principles that generalize well beyond our apparatus. First, $2f$ Fourier projection with phase-anchored differential readout evaluates the energies of arbitrary-range, translation-invariant Hermitian couplings and an in-plane vector field in $O(1)$ exposures without optical reconfiguration. Using two-dimensional Sidon-set spatial layouts~\cite{li2025sidon}, the same principle can also realize general coupling matrices. Second, quadrature heat-bath sampling reconstructs the exact single-harmonic energy curve from collective block rotations, providing a general route to noise-tolerant thermodynamic sampling on physical simulators with pairwise cosine couplings and single-site fields.

Looking ahead, higher-harmonic or anisotropic reciprocal-\allowbreak space masks and multichannel complex-\allowbreak amplitude multiplexing can extend this $2f$ phase-encoding architecture to broader frustrated and non-coplanar spin models. Because the number of optical exposures per energy evaluation is independent of the spin count $N$, the update rate is limited primarily by electro-optic modulation, detection, and feedback speeds rather than system size. Migrating to kHz-to-GHz SLMs or integrated optical phased arrays~\cite{cotter1990,zhang2014,conkey2012,sun2013,panuski2022,trajtenberg2026} could push single-step sampling to microsecond or nanosecond timescales. Beyond large-scale studies of non-equilibrium defect coarsening, computing dense long-range or arbitrary complex couplings optically in parallel eases the memory-access and wiring bottlenecks of digital processors. Combined with quadrature heat-bath sampling, this optical parallelism provides a promising architecture for programmable statistical physics and continuous-spin computation~\cite{shastri2021,mcmahon2023}.

\begin{acknowledgments}
This work was supported by the National Natural Science Foundation of China (Grant Nos. 62675113 and 62275097).
\end{acknowledgments}

\section*{Data and code availability}
The experimental data and analysis scripts supporting the findings of this study will be made available upon reasonable request.

\bibliography{bib/references}

\begin{thebibliography}{40}%
\makeatletter
\providecommand \@ifxundefined [1]{%
 \@ifx{#1\undefined}
}%
\providecommand \@ifnum [1]{%
 \ifnum #1\expandafter \@firstoftwo
 \else \expandafter \@secondoftwo
 \fi
}%
\providecommand \@ifx [1]{%
 \ifx #1\expandafter \@firstoftwo
 \else \expandafter \@secondoftwo
 \fi
}%
\providecommand \natexlab [1]{#1}%
\providecommand \enquote  [1]{``#1''}%
\providecommand \bibnamefont  [1]{#1}%
\providecommand \bibfnamefont [1]{#1}%
\providecommand \citenamefont [1]{#1}%
\providecommand \href@noop [0]{\@secondoftwo}%
\providecommand \href [0]{\begingroup \@sanitize@url \@href}%
\providecommand \@href[1]{\@@startlink{#1}\@@href}%
\providecommand \@@href[1]{\endgroup#1\@@endlink}%
\providecommand \@sanitize@url [0]{\catcode `\\12\catcode `\$12\catcode
  `\&12\catcode `\#12\catcode `\^12\catcode `\_12\catcode `\%12\relax}%
\providecommand \@@startlink[1]{}%
\providecommand \@@endlink[0]{}%
\providecommand \url  [0]{\begingroup\@sanitize@url \@url }%
\providecommand \@url [1]{\endgroup\@href {#1}{\urlprefix }}%
\providecommand \urlprefix  [0]{URL }%
\providecommand \Eprint [0]{\href }%
\providecommand \doibase [0]{https://doi.org/}%
\providecommand \selectlanguage [0]{\@gobble}%
\providecommand \bibinfo  [0]{\@secondoftwo}%
\providecommand \bibfield  [0]{\@secondoftwo}%
\providecommand \translation [1]{[#1]}%
\providecommand \BibitemOpen [0]{}%
\providecommand \bibitemStop [0]{}%
\providecommand \bibitemNoStop [0]{.\EOS\space}%
\providecommand \EOS [0]{\spacefactor3000\relax}%
\providecommand \BibitemShut  [1]{\csname bibitem#1\endcsname}%
\let\auto@bib@innerbib\@empty
%</preamble>
\bibitem [{\citenamefont {Dzyaloshinsky}(1958)}]{dzyaloshinsky1958}%
  \BibitemOpen
  \bibfield  {author} {\bibinfo {author} {\bibfnamefont {I.}~\bibnamefont
  {Dzyaloshinsky}},\ }\bibfield  {title} {\bibinfo {title} {A thermodynamic
  theory of ``weak'' ferromagnetism of antiferromagnetics},\ }\href@noop {}
  {\bibfield  {journal} {\bibinfo  {journal} {J. Phys. Chem. Solids}\ }\textbf
  {\bibinfo {volume} {4}},\ \bibinfo {pages} {241} (\bibinfo {year}
  {1958})}\BibitemShut {NoStop}%
\bibitem [{\citenamefont {Moriya}(1960)}]{moriya1960}%
  \BibitemOpen
  \bibfield  {author} {\bibinfo {author} {\bibfnamefont {T.}~\bibnamefont
  {Moriya}},\ }\bibfield  {title} {\bibinfo {title} {Anisotropic superexchange
  interaction and weak ferromagnetism},\ }\href@noop {} {\bibfield  {journal}
  {\bibinfo  {journal} {Phys. Rev.}\ }\textbf {\bibinfo {volume} {120}},\
  \bibinfo {pages} {91} (\bibinfo {year} {1960})}\BibitemShut {NoStop}%
\bibitem [{\citenamefont {Dzyaloshinskii}(1965)}]{dzyaloshinskii1965}%
  \BibitemOpen
  \bibfield  {author} {\bibinfo {author} {\bibfnamefont {I.~E.}\ \bibnamefont
  {Dzyaloshinskii}},\ }\bibfield  {title} {\bibinfo {title} {Theory of
  helicoidal structures in antiferromagnets. {III}},\ }\href@noop {} {\bibfield
   {journal} {\bibinfo  {journal} {Sov. Phys. JETP}\ }\textbf {\bibinfo
  {volume} {20}},\ \bibinfo {pages} {665} (\bibinfo {year} {1965})},\ \bibinfo
  {note} {orig. \textit{Zh. Eksp. Teor. Fiz.} \textbf{47}, 992--1004
  (1964)}\BibitemShut {NoStop}%
\bibitem [{\citenamefont {Bak}\ and\ \citenamefont {Jensen}(1980)}]{bak1980}%
  \BibitemOpen
  \bibfield  {author} {\bibinfo {author} {\bibfnamefont {P.}~\bibnamefont
  {Bak}}\ and\ \bibinfo {author} {\bibfnamefont {M.~H.}\ \bibnamefont
  {Jensen}},\ }\bibfield  {title} {\bibinfo {title} {Theory of helical magnetic
  structures and phase transitions in {MnSi} and {FeGe}},\ }\href@noop {}
  {\bibfield  {journal} {\bibinfo  {journal} {J. Phys. C: Solid State Phys.}\
  }\textbf {\bibinfo {volume} {13}},\ \bibinfo {pages} {L881} (\bibinfo {year}
  {1980})}\BibitemShut {NoStop}%
\bibitem [{\citenamefont {Togawa}\ \emph {et~al.}(2012)\citenamefont {Togawa},
  \citenamefont {Koyama}, \citenamefont {Takayanagi}, \citenamefont {Mori},
  \citenamefont {Kousaka}, \citenamefont {Akimitsu}, \citenamefont {Nishihara},
  \citenamefont {Inoue}, \citenamefont {Ovchinnikov},\ and\ \citenamefont
  {Kishine}}]{togawa2012}%
  \BibitemOpen
  \bibfield  {author} {\bibinfo {author} {\bibfnamefont {Y.}~\bibnamefont
  {Togawa}}, \bibinfo {author} {\bibfnamefont {T.}~\bibnamefont {Koyama}},
  \bibinfo {author} {\bibfnamefont {K.}~\bibnamefont {Takayanagi}}, \bibinfo
  {author} {\bibfnamefont {S.}~\bibnamefont {Mori}}, \bibinfo {author}
  {\bibfnamefont {Y.}~\bibnamefont {Kousaka}}, \bibinfo {author} {\bibfnamefont
  {J.}~\bibnamefont {Akimitsu}}, \bibinfo {author} {\bibfnamefont
  {S.}~\bibnamefont {Nishihara}}, \bibinfo {author} {\bibfnamefont
  {K.}~\bibnamefont {Inoue}}, \bibinfo {author} {\bibfnamefont {A.~S.}\
  \bibnamefont {Ovchinnikov}},\ and\ \bibinfo {author} {\bibfnamefont
  {J.}~\bibnamefont {Kishine}},\ }\bibfield  {title} {\bibinfo {title} {Chiral
  magnetic soliton lattice on a chiral helimagnet},\ }\href@noop {} {\bibfield
  {journal} {\bibinfo  {journal} {Phys. Rev. Lett.}\ }\textbf {\bibinfo
  {volume} {108}},\ \bibinfo {pages} {107202} (\bibinfo {year}
  {2012})}\BibitemShut {NoStop}%
\bibitem [{\citenamefont {Togawa}\ \emph {et~al.}(2016)\citenamefont {Togawa},
  \citenamefont {Kousaka}, \citenamefont {Inoue},\ and\ \citenamefont
  {Kishine}}]{togawa2016}%
  \BibitemOpen
  \bibfield  {author} {\bibinfo {author} {\bibfnamefont {Y.}~\bibnamefont
  {Togawa}}, \bibinfo {author} {\bibfnamefont {Y.}~\bibnamefont {Kousaka}},
  \bibinfo {author} {\bibfnamefont {K.}~\bibnamefont {Inoue}},\ and\ \bibinfo
  {author} {\bibfnamefont {J.}~\bibnamefont {Kishine}},\ }\bibfield  {title}
  {\bibinfo {title} {Symmetry, structure, and dynamics of monoaxial chiral
  magnets},\ }\href@noop {} {\bibfield  {journal} {\bibinfo  {journal} {J.
  Phys. Soc. Jpn.}\ }\textbf {\bibinfo {volume} {85}},\ \bibinfo {pages}
  {112001} (\bibinfo {year} {2016})}\BibitemShut {NoStop}%
\bibitem [{\citenamefont {M{\"u}hlbauer}\ \emph {et~al.}(2009)\citenamefont
  {M{\"u}hlbauer}, \citenamefont {Binz}, \citenamefont {Jonietz}, \citenamefont
  {Pfleiderer}, \citenamefont {Rosch}, \citenamefont {Neubauer}, \citenamefont
  {Georgii},\ and\ \citenamefont {B{\"o}ni}}]{muhlbauer2009}%
  \BibitemOpen
  \bibfield  {author} {\bibinfo {author} {\bibfnamefont {S.}~\bibnamefont
  {M{\"u}hlbauer}}, \bibinfo {author} {\bibfnamefont {B.}~\bibnamefont {Binz}},
  \bibinfo {author} {\bibfnamefont {F.}~\bibnamefont {Jonietz}}, \bibinfo
  {author} {\bibfnamefont {C.}~\bibnamefont {Pfleiderer}}, \bibinfo {author}
  {\bibfnamefont {A.}~\bibnamefont {Rosch}}, \bibinfo {author} {\bibfnamefont
  {A.}~\bibnamefont {Neubauer}}, \bibinfo {author} {\bibfnamefont
  {R.}~\bibnamefont {Georgii}},\ and\ \bibinfo {author} {\bibfnamefont
  {P.}~\bibnamefont {B{\"o}ni}},\ }\bibfield  {title} {\bibinfo {title}
  {Skyrmion lattice in a chiral magnet},\ }\href@noop {} {\bibfield  {journal}
  {\bibinfo  {journal} {Science}\ }\textbf {\bibinfo {volume} {323}},\ \bibinfo
  {pages} {915} (\bibinfo {year} {2009})}\BibitemShut {NoStop}%
\bibitem [{\citenamefont {Nagaosa}\ and\ \citenamefont
  {Tokura}(2013)}]{nagaosa2013}%
  \BibitemOpen
  \bibfield  {author} {\bibinfo {author} {\bibfnamefont {N.}~\bibnamefont
  {Nagaosa}}\ and\ \bibinfo {author} {\bibfnamefont {Y.}~\bibnamefont
  {Tokura}},\ }\bibfield  {title} {\bibinfo {title} {Topological properties and
  dynamics of magnetic skyrmions},\ }\href@noop {} {\bibfield  {journal}
  {\bibinfo  {journal} {Nat. Nanotechnol.}\ }\textbf {\bibinfo {volume} {8}},\
  \bibinfo {pages} {899} (\bibinfo {year} {2013})}\BibitemShut {NoStop}%
\bibitem [{\citenamefont {Aharonov}\ and\ \citenamefont
  {Casher}(1984)}]{aharonov1984}%
  \BibitemOpen
  \bibfield  {author} {\bibinfo {author} {\bibfnamefont {Y.}~\bibnamefont
  {Aharonov}}\ and\ \bibinfo {author} {\bibfnamefont {A.}~\bibnamefont
  {Casher}},\ }\bibfield  {title} {\bibinfo {title} {Topological quantum
  effects for neutral particles},\ }\href@noop {} {\bibfield  {journal}
  {\bibinfo  {journal} {Phys. Rev. Lett.}\ }\textbf {\bibinfo {volume} {53}},\
  \bibinfo {pages} {319} (\bibinfo {year} {1984})}\BibitemShut {NoStop}%
\bibitem [{\citenamefont {Katsura}\ \emph {et~al.}(2010)\citenamefont
  {Katsura}, \citenamefont {Nagaosa},\ and\ \citenamefont {Lee}}]{katsura2010}%
  \BibitemOpen
  \bibfield  {author} {\bibinfo {author} {\bibfnamefont {H.}~\bibnamefont
  {Katsura}}, \bibinfo {author} {\bibfnamefont {N.}~\bibnamefont {Nagaosa}},\
  and\ \bibinfo {author} {\bibfnamefont {P.~A.}\ \bibnamefont {Lee}},\
  }\bibfield  {title} {\bibinfo {title} {Theory of the thermal {Hall} effect in
  quantum magnets},\ }\href@noop {} {\bibfield  {journal} {\bibinfo  {journal}
  {Phys. Rev. Lett.}\ }\textbf {\bibinfo {volume} {104}},\ \bibinfo {pages}
  {066403} (\bibinfo {year} {2010})}\BibitemShut {NoStop}%
\bibitem [{\citenamefont {Onose}\ \emph {et~al.}(2010)\citenamefont {Onose},
  \citenamefont {Ideue}, \citenamefont {Katsura}, \citenamefont {Shiomi},
  \citenamefont {Nagaosa},\ and\ \citenamefont {Tokura}}]{onose2010}%
  \BibitemOpen
  \bibfield  {author} {\bibinfo {author} {\bibfnamefont {Y.}~\bibnamefont
  {Onose}}, \bibinfo {author} {\bibfnamefont {T.}~\bibnamefont {Ideue}},
  \bibinfo {author} {\bibfnamefont {H.}~\bibnamefont {Katsura}}, \bibinfo
  {author} {\bibfnamefont {Y.}~\bibnamefont {Shiomi}}, \bibinfo {author}
  {\bibfnamefont {N.}~\bibnamefont {Nagaosa}},\ and\ \bibinfo {author}
  {\bibfnamefont {Y.}~\bibnamefont {Tokura}},\ }\bibfield  {title} {\bibinfo
  {title} {Observation of the magnon {Hall} effect},\ }\href@noop {} {\bibfield
   {journal} {\bibinfo  {journal} {Science}\ }\textbf {\bibinfo {volume}
  {329}},\ \bibinfo {pages} {297} (\bibinfo {year} {2010})}\BibitemShut
  {NoStop}%
\bibitem [{\citenamefont {Struck}\ \emph {et~al.}(2011)\citenamefont {Struck},
  \citenamefont {{\"O}lschl{\"a}ger}, \citenamefont {Le~Targat}, \citenamefont
  {Soltan-Panahi}, \citenamefont {Eckardt}, \citenamefont {Lewenstein},
  \citenamefont {Windpassinger},\ and\ \citenamefont {Sengstock}}]{struck2011}%
  \BibitemOpen
  \bibfield  {author} {\bibinfo {author} {\bibfnamefont {J.}~\bibnamefont
  {Struck}}, \bibinfo {author} {\bibfnamefont {C.}~\bibnamefont
  {{\"O}lschl{\"a}ger}}, \bibinfo {author} {\bibfnamefont {R.}~\bibnamefont
  {Le~Targat}}, \bibinfo {author} {\bibfnamefont {P.}~\bibnamefont
  {Soltan-Panahi}}, \bibinfo {author} {\bibfnamefont {A.}~\bibnamefont
  {Eckardt}}, \bibinfo {author} {\bibfnamefont {M.}~\bibnamefont {Lewenstein}},
  \bibinfo {author} {\bibfnamefont {P.}~\bibnamefont {Windpassinger}},\ and\
  \bibinfo {author} {\bibfnamefont {K.}~\bibnamefont {Sengstock}},\ }\bibfield
  {title} {\bibinfo {title} {Quantum simulation of frustrated classical
  magnetism in triangular optical lattices},\ }\href@noop {} {\bibfield
  {journal} {\bibinfo  {journal} {Science}\ }\textbf {\bibinfo {volume}
  {333}},\ \bibinfo {pages} {996} (\bibinfo {year} {2011})}\BibitemShut
  {NoStop}%
\bibitem [{\citenamefont {Berloff}\ \emph {et~al.}(2017)\citenamefont
  {Berloff}, \citenamefont {Silva}, \citenamefont {Kalinin}, \citenamefont
  {Askitopoulos}, \citenamefont {T{\"o}pfer}, \citenamefont {Cilibrizzi},
  \citenamefont {Langbein},\ and\ \citenamefont {Lagoudakis}}]{berloff2017}%
  \BibitemOpen
  \bibfield  {author} {\bibinfo {author} {\bibfnamefont {N.~G.}\ \bibnamefont
  {Berloff}}, \bibinfo {author} {\bibfnamefont {M.}~\bibnamefont {Silva}},
  \bibinfo {author} {\bibfnamefont {K.}~\bibnamefont {Kalinin}}, \bibinfo
  {author} {\bibfnamefont {A.}~\bibnamefont {Askitopoulos}}, \bibinfo {author}
  {\bibfnamefont {J.~D.}\ \bibnamefont {T{\"o}pfer}}, \bibinfo {author}
  {\bibfnamefont {P.}~\bibnamefont {Cilibrizzi}}, \bibinfo {author}
  {\bibfnamefont {W.}~\bibnamefont {Langbein}},\ and\ \bibinfo {author}
  {\bibfnamefont {P.~G.}\ \bibnamefont {Lagoudakis}},\ }\bibfield  {title}
  {\bibinfo {title} {Realizing the classical {XY} {Hamiltonian} in polariton
  simulators},\ }\href@noop {} {\bibfield  {journal} {\bibinfo  {journal} {Nat.
  Mater.}\ }\textbf {\bibinfo {volume} {16}},\ \bibinfo {pages} {1120}
  (\bibinfo {year} {2017})}\BibitemShut {NoStop}%
\bibitem [{\citenamefont {King}\ \emph {et~al.}(2018)\citenamefont {King},
  \citenamefont {Carrasquilla}, \citenamefont {Raymond}, \citenamefont
  {Ozfidan}, \citenamefont {Andriyash}, \citenamefont {Berkley}, \citenamefont
  {Reis}, \citenamefont {Lanting}, \citenamefont {Harris}, \citenamefont
  {Altomare}, \citenamefont {Boothby}, \citenamefont {Bunyk}, \citenamefont
  {Enderud}, \citenamefont {Fr{\'e}chette}, \citenamefont {Hoskinson},
  \citenamefont {Ladizinsky}, \citenamefont {Oh}, \citenamefont
  {Poulin-Lamarre}, \citenamefont {Rich}, \citenamefont {Sato}, \citenamefont
  {Smirnov}, \citenamefont {Swenson}, \citenamefont {Volkmann}, \citenamefont
  {Whittaker}, \citenamefont {Yao}, \citenamefont {Ladizinsky}, \citenamefont
  {Johnson}, \citenamefont {Hilton},\ and\ \citenamefont {Amin}}]{king2018}%
  \BibitemOpen
  \bibfield  {author} {\bibinfo {author} {\bibfnamefont {A.~D.}\ \bibnamefont
  {King}}, \bibinfo {author} {\bibfnamefont {J.}~\bibnamefont {Carrasquilla}},
  \bibinfo {author} {\bibfnamefont {J.}~\bibnamefont {Raymond}}, \bibinfo
  {author} {\bibfnamefont {I.}~\bibnamefont {Ozfidan}}, \bibinfo {author}
  {\bibfnamefont {E.}~\bibnamefont {Andriyash}}, \bibinfo {author}
  {\bibfnamefont {A.~J.}\ \bibnamefont {Berkley}}, \bibinfo {author}
  {\bibfnamefont {M.}~\bibnamefont {Reis}}, \bibinfo {author} {\bibfnamefont
  {T.~M.}\ \bibnamefont {Lanting}}, \bibinfo {author} {\bibfnamefont
  {R.}~\bibnamefont {Harris}}, \bibinfo {author} {\bibfnamefont
  {F.}~\bibnamefont {Altomare}}, \bibinfo {author} {\bibfnamefont
  {K.}~\bibnamefont {Boothby}}, \bibinfo {author} {\bibfnamefont {P.~I.}\
  \bibnamefont {Bunyk}}, \bibinfo {author} {\bibfnamefont {C.}~\bibnamefont
  {Enderud}}, \bibinfo {author} {\bibfnamefont {A.}~\bibnamefont
  {Fr{\'e}chette}}, \bibinfo {author} {\bibfnamefont {E.}~\bibnamefont
  {Hoskinson}}, \bibinfo {author} {\bibfnamefont {N.}~\bibnamefont
  {Ladizinsky}}, \bibinfo {author} {\bibfnamefont {T.}~\bibnamefont {Oh}},
  \bibinfo {author} {\bibfnamefont {G.}~\bibnamefont {Poulin-Lamarre}},
  \bibinfo {author} {\bibfnamefont {C.}~\bibnamefont {Rich}}, \bibinfo {author}
  {\bibfnamefont {Y.}~\bibnamefont {Sato}}, \bibinfo {author} {\bibfnamefont
  {A.~Y.}\ \bibnamefont {Smirnov}}, \bibinfo {author} {\bibfnamefont {L.~J.}\
  \bibnamefont {Swenson}}, \bibinfo {author} {\bibfnamefont {M.~H.}\
  \bibnamefont {Volkmann}}, \bibinfo {author} {\bibfnamefont {J.~D.}\
  \bibnamefont {Whittaker}}, \bibinfo {author} {\bibfnamefont {J.~J.}\
  \bibnamefont {Yao}}, \bibinfo {author} {\bibfnamefont {E.}~\bibnamefont
  {Ladizinsky}}, \bibinfo {author} {\bibfnamefont {M.~W.}\ \bibnamefont
  {Johnson}}, \bibinfo {author} {\bibfnamefont {J.}~\bibnamefont {Hilton}},\
  and\ \bibinfo {author} {\bibfnamefont {M.~H.~S.}\ \bibnamefont {Amin}},\
  }\bibfield  {title} {\bibinfo {title} {Observation of topological phenomena
  in a programmable lattice of 1,800 qubits},\ }\href@noop {} {\bibfield
  {journal} {\bibinfo  {journal} {Nature}\ }\textbf {\bibinfo {volume} {560}},\
  \bibinfo {pages} {456} (\bibinfo {year} {2018})}\BibitemShut {NoStop}%
\bibitem [{\citenamefont {Marandi}\ \emph {et~al.}(2014)\citenamefont
  {Marandi}, \citenamefont {Wang}, \citenamefont {Takata}, \citenamefont
  {Byer},\ and\ \citenamefont {Yamamoto}}]{marandi2014}%
  \BibitemOpen
  \bibfield  {author} {\bibinfo {author} {\bibfnamefont {A.}~\bibnamefont
  {Marandi}}, \bibinfo {author} {\bibfnamefont {Z.}~\bibnamefont {Wang}},
  \bibinfo {author} {\bibfnamefont {K.}~\bibnamefont {Takata}}, \bibinfo
  {author} {\bibfnamefont {R.~L.}\ \bibnamefont {Byer}},\ and\ \bibinfo
  {author} {\bibfnamefont {Y.}~\bibnamefont {Yamamoto}},\ }\bibfield  {title}
  {\bibinfo {title} {Network of time-multiplexed optical parametric oscillators
  as a coherent {Ising} machine},\ }\href@noop {} {\bibfield  {journal}
  {\bibinfo  {journal} {Nat. Photonics}\ }\textbf {\bibinfo {volume} {8}},\
  \bibinfo {pages} {937} (\bibinfo {year} {2014})}\BibitemShut {NoStop}%
\bibitem [{\citenamefont {Inagaki}\ \emph {et~al.}(2016)\citenamefont
  {Inagaki}, \citenamefont {Haribara}, \citenamefont {Igarashi}, \citenamefont
  {Sonobe}, \citenamefont {Tamate}, \citenamefont {Honjo}, \citenamefont
  {Marandi}, \citenamefont {McMahon}, \citenamefont {Umeki}, \citenamefont
  {Enbutsu}, \citenamefont {Tadanaga}, \citenamefont {Takenouchi},
  \citenamefont {Aihara}, \citenamefont {Kawarabayashi}, \citenamefont {Inoue},
  \citenamefont {Utsunomiya},\ and\ \citenamefont {Takesue}}]{inagaki2016}%
  \BibitemOpen
  \bibfield  {author} {\bibinfo {author} {\bibfnamefont {T.}~\bibnamefont
  {Inagaki}}, \bibinfo {author} {\bibfnamefont {Y.}~\bibnamefont {Haribara}},
  \bibinfo {author} {\bibfnamefont {K.}~\bibnamefont {Igarashi}}, \bibinfo
  {author} {\bibfnamefont {T.}~\bibnamefont {Sonobe}}, \bibinfo {author}
  {\bibfnamefont {S.}~\bibnamefont {Tamate}}, \bibinfo {author} {\bibfnamefont
  {T.}~\bibnamefont {Honjo}}, \bibinfo {author} {\bibfnamefont
  {A.}~\bibnamefont {Marandi}}, \bibinfo {author} {\bibfnamefont {P.~L.}\
  \bibnamefont {McMahon}}, \bibinfo {author} {\bibfnamefont {T.}~\bibnamefont
  {Umeki}}, \bibinfo {author} {\bibfnamefont {K.}~\bibnamefont {Enbutsu}},
  \bibinfo {author} {\bibfnamefont {O.}~\bibnamefont {Tadanaga}}, \bibinfo
  {author} {\bibfnamefont {H.}~\bibnamefont {Takenouchi}}, \bibinfo {author}
  {\bibfnamefont {K.}~\bibnamefont {Aihara}}, \bibinfo {author} {\bibfnamefont
  {K.-I.}\ \bibnamefont {Kawarabayashi}}, \bibinfo {author} {\bibfnamefont
  {K.}~\bibnamefont {Inoue}}, \bibinfo {author} {\bibfnamefont
  {S.}~\bibnamefont {Utsunomiya}},\ and\ \bibinfo {author} {\bibfnamefont
  {H.}~\bibnamefont {Takesue}},\ }\bibfield  {title} {\bibinfo {title} {A
  coherent {Ising} machine for 2000-node optimization problems},\ }\href@noop
  {} {\bibfield  {journal} {\bibinfo  {journal} {Science}\ }\textbf {\bibinfo
  {volume} {354}},\ \bibinfo {pages} {603} (\bibinfo {year}
  {2016})}\BibitemShut {NoStop}%
\bibitem [{\citenamefont {McMahon}\ \emph {et~al.}(2016)\citenamefont
  {McMahon}, \citenamefont {Marandi}, \citenamefont {Haribara}, \citenamefont
  {Hamerly}, \citenamefont {Langrock}, \citenamefont {Tamate}, \citenamefont
  {Inagaki}, \citenamefont {Takesue}, \citenamefont {Utsunomiya}, \citenamefont
  {Aihara}, \citenamefont {Byer}, \citenamefont {Fejer}, \citenamefont
  {Mabuchi},\ and\ \citenamefont {Yamamoto}}]{mcmahon2016}%
  \BibitemOpen
  \bibfield  {author} {\bibinfo {author} {\bibfnamefont {P.~L.}\ \bibnamefont
  {McMahon}}, \bibinfo {author} {\bibfnamefont {A.}~\bibnamefont {Marandi}},
  \bibinfo {author} {\bibfnamefont {Y.}~\bibnamefont {Haribara}}, \bibinfo
  {author} {\bibfnamefont {R.}~\bibnamefont {Hamerly}}, \bibinfo {author}
  {\bibfnamefont {C.}~\bibnamefont {Langrock}}, \bibinfo {author}
  {\bibfnamefont {S.}~\bibnamefont {Tamate}}, \bibinfo {author} {\bibfnamefont
  {T.}~\bibnamefont {Inagaki}}, \bibinfo {author} {\bibfnamefont
  {H.}~\bibnamefont {Takesue}}, \bibinfo {author} {\bibfnamefont
  {S.}~\bibnamefont {Utsunomiya}}, \bibinfo {author} {\bibfnamefont
  {K.}~\bibnamefont {Aihara}}, \bibinfo {author} {\bibfnamefont {R.~L.}\
  \bibnamefont {Byer}}, \bibinfo {author} {\bibfnamefont {M.~M.}\ \bibnamefont
  {Fejer}}, \bibinfo {author} {\bibfnamefont {H.}~\bibnamefont {Mabuchi}},\
  and\ \bibinfo {author} {\bibfnamefont {Y.}~\bibnamefont {Yamamoto}},\
  }\bibfield  {title} {\bibinfo {title} {A fully programmable 100-spin coherent
  {Ising} machine with all-to-all connections},\ }\href@noop {} {\bibfield
  {journal} {\bibinfo  {journal} {Science}\ }\textbf {\bibinfo {volume}
  {354}},\ \bibinfo {pages} {614} (\bibinfo {year} {2016})}\BibitemShut
  {NoStop}%
\bibitem [{\citenamefont {Nixon}\ \emph {et~al.}(2013)\citenamefont {Nixon},
  \citenamefont {Ronen}, \citenamefont {Friesem},\ and\ \citenamefont
  {Davidson}}]{nixon2013}%
  \BibitemOpen
  \bibfield  {author} {\bibinfo {author} {\bibfnamefont {M.}~\bibnamefont
  {Nixon}}, \bibinfo {author} {\bibfnamefont {E.}~\bibnamefont {Ronen}},
  \bibinfo {author} {\bibfnamefont {A.~A.}\ \bibnamefont {Friesem}},\ and\
  \bibinfo {author} {\bibfnamefont {N.}~\bibnamefont {Davidson}},\ }\bibfield
  {title} {\bibinfo {title} {Observing geometric frustration with thousands of
  coupled lasers},\ }\href@noop {} {\bibfield  {journal} {\bibinfo  {journal}
  {Phys. Rev. Lett.}\ }\textbf {\bibinfo {volume} {110}},\ \bibinfo {pages}
  {184102} (\bibinfo {year} {2013})}\BibitemShut {NoStop}%
\bibitem [{\citenamefont {Parto}\ \emph {et~al.}(2020)\citenamefont {Parto},
  \citenamefont {Hayenga}, \citenamefont {Marandi}, \citenamefont
  {Christodoulides},\ and\ \citenamefont {Khajavikhan}}]{parto2020}%
  \BibitemOpen
  \bibfield  {author} {\bibinfo {author} {\bibfnamefont {M.}~\bibnamefont
  {Parto}}, \bibinfo {author} {\bibfnamefont {W.~E.}\ \bibnamefont {Hayenga}},
  \bibinfo {author} {\bibfnamefont {A.}~\bibnamefont {Marandi}}, \bibinfo
  {author} {\bibfnamefont {D.~N.}\ \bibnamefont {Christodoulides}},\ and\
  \bibinfo {author} {\bibfnamefont {M.}~\bibnamefont {Khajavikhan}},\
  }\bibfield  {title} {\bibinfo {title} {Realizing spin {Hamiltonians} in
  nanoscale active photonic lattices},\ }\href@noop {} {\bibfield  {journal}
  {\bibinfo  {journal} {Nat. Mater.}\ }\textbf {\bibinfo {volume} {19}},\
  \bibinfo {pages} {725} (\bibinfo {year} {2020})}\BibitemShut {NoStop}%
\bibitem [{\citenamefont {Mahler}\ \emph {et~al.}(2025)\citenamefont {Mahler},
  \citenamefont {Bernstein}, \citenamefont {Gadasi}, \citenamefont {Arwas},
  \citenamefont {Friesem},\ and\ \citenamefont {Davidson}}]{mahler2025}%
  \BibitemOpen
  \bibfield  {author} {\bibinfo {author} {\bibfnamefont {S.}~\bibnamefont
  {Mahler}}, \bibinfo {author} {\bibfnamefont {E.}~\bibnamefont {Bernstein}},
  \bibinfo {author} {\bibfnamefont {S.}~\bibnamefont {Gadasi}}, \bibinfo
  {author} {\bibfnamefont {G.}~\bibnamefont {Arwas}}, \bibinfo {author}
  {\bibfnamefont {A.~A.}\ \bibnamefont {Friesem}},\ and\ \bibinfo {author}
  {\bibfnamefont {N.}~\bibnamefont {Davidson}},\ }\bibfield  {title} {\bibinfo
  {title} {Programmable all-optical spin simulator with artificial gauge
  fields},\ }\href@noop {} {\bibfield  {journal} {\bibinfo  {journal} {Phys.
  Rev. Lett.}\ }\textbf {\bibinfo {volume} {135}},\ \bibinfo {pages} {083804}
  (\bibinfo {year} {2025})}\BibitemShut {NoStop}%
\bibitem [{\citenamefont {Pierangeli}\ \emph {et~al.}(2019)\citenamefont
  {Pierangeli}, \citenamefont {Marcucci},\ and\ \citenamefont
  {Conti}}]{pierangeli2019}%
  \BibitemOpen
  \bibfield  {author} {\bibinfo {author} {\bibfnamefont {D.}~\bibnamefont
  {Pierangeli}}, \bibinfo {author} {\bibfnamefont {G.}~\bibnamefont
  {Marcucci}},\ and\ \bibinfo {author} {\bibfnamefont {C.}~\bibnamefont
  {Conti}},\ }\bibfield  {title} {\bibinfo {title} {Large-scale photonic
  {Ising} machine by spatial light modulation},\ }\href@noop {} {\bibfield
  {journal} {\bibinfo  {journal} {Phys. Rev. Lett.}\ }\textbf {\bibinfo
  {volume} {122}},\ \bibinfo {pages} {213902} (\bibinfo {year}
  {2019})}\BibitemShut {NoStop}%
\bibitem [{\citenamefont {Fang}\ \emph {et~al.}(2021)\citenamefont {Fang},
  \citenamefont {Huang},\ and\ \citenamefont {Ruan}}]{fang2021}%
  \BibitemOpen
  \bibfield  {author} {\bibinfo {author} {\bibfnamefont {Y.}~\bibnamefont
  {Fang}}, \bibinfo {author} {\bibfnamefont {J.}~\bibnamefont {Huang}},\ and\
  \bibinfo {author} {\bibfnamefont {Z.}~\bibnamefont {Ruan}},\ }\bibfield
  {title} {\bibinfo {title} {Experimental observation of phase transitions in
  spatial photonic {Ising} machine},\ }\href@noop {} {\bibfield  {journal}
  {\bibinfo  {journal} {Phys. Rev. Lett.}\ }\textbf {\bibinfo {volume} {127}},\
  \bibinfo {pages} {043902} (\bibinfo {year} {2021})}\BibitemShut {NoStop}%
\bibitem [{\citenamefont {Sun}\ \emph {et~al.}(2022)\citenamefont {Sun},
  \citenamefont {Zhang}, \citenamefont {Liu}, \citenamefont {Liu},\ and\
  \citenamefont {He}}]{sun2022}%
  \BibitemOpen
  \bibfield  {author} {\bibinfo {author} {\bibfnamefont {W.}~\bibnamefont
  {Sun}}, \bibinfo {author} {\bibfnamefont {W.}~\bibnamefont {Zhang}}, \bibinfo
  {author} {\bibfnamefont {Y.}~\bibnamefont {Liu}}, \bibinfo {author}
  {\bibfnamefont {Q.}~\bibnamefont {Liu}},\ and\ \bibinfo {author}
  {\bibfnamefont {Z.}~\bibnamefont {He}},\ }\bibfield  {title} {\bibinfo
  {title} {Quadrature photonic spatial {Ising} machine},\ }\href@noop {}
  {\bibfield  {journal} {\bibinfo  {journal} {Opt. Lett.}\ }\textbf {\bibinfo
  {volume} {47}},\ \bibinfo {pages} {1498} (\bibinfo {year}
  {2022})}\BibitemShut {NoStop}%
\bibitem [{\citenamefont {Luo}\ \emph {et~al.}(2023)\citenamefont {Luo},
  \citenamefont {Mi}, \citenamefont {Huang},\ and\ \citenamefont
  {Ruan}}]{luo2023}%
  \BibitemOpen
  \bibfield  {author} {\bibinfo {author} {\bibfnamefont {L.}~\bibnamefont
  {Luo}}, \bibinfo {author} {\bibfnamefont {Z.}~\bibnamefont {Mi}}, \bibinfo
  {author} {\bibfnamefont {J.}~\bibnamefont {Huang}},\ and\ \bibinfo {author}
  {\bibfnamefont {Z.}~\bibnamefont {Ruan}},\ }\bibfield  {title} {\bibinfo
  {title} {Wavelength-division multiplexing optical {Ising} simulator enabling
  fully programmable spin couplings and external magnetic fields},\ }\href@noop
  {} {\bibfield  {journal} {\bibinfo  {journal} {Sci. Adv.}\ }\textbf {\bibinfo
  {volume} {9}},\ \bibinfo {pages} {eadg6238} (\bibinfo {year}
  {2023})}\BibitemShut {NoStop}%
\bibitem [{\citenamefont {Sakabe}\ \emph {et~al.}(2023)\citenamefont {Sakabe},
  \citenamefont {Shimomura}, \citenamefont {Ogura}, \citenamefont {Okubo},
  \citenamefont {Yamashita}, \citenamefont {Suzuki},\ and\ \citenamefont
  {Tanida}}]{sakabe2023}%
  \BibitemOpen
  \bibfield  {author} {\bibinfo {author} {\bibfnamefont {T.}~\bibnamefont
  {Sakabe}}, \bibinfo {author} {\bibfnamefont {S.}~\bibnamefont {Shimomura}},
  \bibinfo {author} {\bibfnamefont {Y.}~\bibnamefont {Ogura}}, \bibinfo
  {author} {\bibfnamefont {K.-i.}\ \bibnamefont {Okubo}}, \bibinfo {author}
  {\bibfnamefont {H.}~\bibnamefont {Yamashita}}, \bibinfo {author}
  {\bibfnamefont {H.}~\bibnamefont {Suzuki}},\ and\ \bibinfo {author}
  {\bibfnamefont {J.}~\bibnamefont {Tanida}},\ }\bibfield  {title} {\bibinfo
  {title} {Spatial-photonic {Ising} machine by space-division multiplexing with
  physically tunable coefficients of a multi-component model},\ }\href@noop {}
  {\bibfield  {journal} {\bibinfo  {journal} {Opt. Express}\ }\textbf {\bibinfo
  {volume} {31}},\ \bibinfo {pages} {44127} (\bibinfo {year}
  {2023})}\BibitemShut {NoStop}%
\bibitem [{\citenamefont {Ouyang}\ \emph {et~al.}(2024)\citenamefont {Ouyang},
  \citenamefont {Liao}, \citenamefont {Feng}, \citenamefont {Li}, \citenamefont
  {Cui}, \citenamefont {Liu}, \citenamefont {Sun}, \citenamefont {Zhang},\ and\
  \citenamefont {Huang}}]{ouyang2024}%
  \BibitemOpen
  \bibfield  {author} {\bibinfo {author} {\bibfnamefont {J.}~\bibnamefont
  {Ouyang}}, \bibinfo {author} {\bibfnamefont {Y.}~\bibnamefont {Liao}},
  \bibinfo {author} {\bibfnamefont {X.}~\bibnamefont {Feng}}, \bibinfo {author}
  {\bibfnamefont {Y.}~\bibnamefont {Li}}, \bibinfo {author} {\bibfnamefont
  {K.}~\bibnamefont {Cui}}, \bibinfo {author} {\bibfnamefont {F.}~\bibnamefont
  {Liu}}, \bibinfo {author} {\bibfnamefont {H.}~\bibnamefont {Sun}}, \bibinfo
  {author} {\bibfnamefont {W.}~\bibnamefont {Zhang}},\ and\ \bibinfo {author}
  {\bibfnamefont {Y.}~\bibnamefont {Huang}},\ }\bibfield  {title} {\bibinfo
  {title} {Programmable and reconfigurable photonic simulator for classical
  {XY} models},\ }\href@noop {} {\bibfield  {journal} {\bibinfo  {journal}
  {Phys. Rev. Appl.}\ }\textbf {\bibinfo {volume} {22}},\ \bibinfo {pages}
  {L021001} (\bibinfo {year} {2024})}\BibitemShut {NoStop}%
\bibitem [{\citenamefont {Feng}\ \emph {et~al.}(2025)\citenamefont {Feng},
  \citenamefont {Li}, \citenamefont {Yuan}, \citenamefont {Hasman},
  \citenamefont {Wang},\ and\ \citenamefont {Chen}}]{feng2025}%
  \BibitemOpen
  \bibfield  {author} {\bibinfo {author} {\bibfnamefont {J.}~\bibnamefont
  {Feng}}, \bibinfo {author} {\bibfnamefont {Z.}~\bibnamefont {Li}}, \bibinfo
  {author} {\bibfnamefont {L.}~\bibnamefont {Yuan}}, \bibinfo {author}
  {\bibfnamefont {E.}~\bibnamefont {Hasman}}, \bibinfo {author} {\bibfnamefont
  {B.}~\bibnamefont {Wang}},\ and\ \bibinfo {author} {\bibfnamefont
  {X.}~\bibnamefont {Chen}},\ }\bibfield  {title} {\bibinfo {title} {Spin
  {Hamiltonian} in the modulated momenta of light},\ }\href@noop {} {\bibfield
  {journal} {\bibinfo  {journal} {Adv. Photonics}\ }\textbf {\bibinfo {volume}
  {7}},\ \bibinfo {pages} {046001} (\bibinfo {year} {2025})}\BibitemShut
  {NoStop}%
\bibitem [{\citenamefont {Veraldi}\ \emph {et~al.}(2025)\citenamefont
  {Veraldi}, \citenamefont {Pierangeli}, \citenamefont {Gentilini},
  \citenamefont {Calvanese~Strinati}, \citenamefont {Sakellariou},
  \citenamefont {Cummins}, \citenamefont {Kamaletdinov}, \citenamefont {Syed},
  \citenamefont {Wang}, \citenamefont {Berloff}, \citenamefont
  {Karanikolopoulos}, \citenamefont {Savvidis},\ and\ \citenamefont
  {Conti}}]{veraldi2025}%
  \BibitemOpen
  \bibfield  {author} {\bibinfo {author} {\bibfnamefont {D.}~\bibnamefont
  {Veraldi}}, \bibinfo {author} {\bibfnamefont {D.}~\bibnamefont {Pierangeli}},
  \bibinfo {author} {\bibfnamefont {S.}~\bibnamefont {Gentilini}}, \bibinfo
  {author} {\bibfnamefont {M.}~\bibnamefont {Calvanese~Strinati}}, \bibinfo
  {author} {\bibfnamefont {J.}~\bibnamefont {Sakellariou}}, \bibinfo {author}
  {\bibfnamefont {J.~S.}\ \bibnamefont {Cummins}}, \bibinfo {author}
  {\bibfnamefont {A.}~\bibnamefont {Kamaletdinov}}, \bibinfo {author}
  {\bibfnamefont {M.}~\bibnamefont {Syed}}, \bibinfo {author} {\bibfnamefont
  {R.~Z.}\ \bibnamefont {Wang}}, \bibinfo {author} {\bibfnamefont {N.~G.}\
  \bibnamefont {Berloff}}, \bibinfo {author} {\bibfnamefont {D.}~\bibnamefont
  {Karanikolopoulos}}, \bibinfo {author} {\bibfnamefont {P.~G.}\ \bibnamefont
  {Savvidis}},\ and\ \bibinfo {author} {\bibfnamefont {C.}~\bibnamefont
  {Conti}},\ }\bibfield  {title} {\bibinfo {title} {Fully programmable spatial
  photonic {Ising} machine by focal plane division},\ }\href@noop {} {\bibfield
   {journal} {\bibinfo  {journal} {Phys. Rev. Lett.}\ }\textbf {\bibinfo
  {volume} {134}},\ \bibinfo {pages} {063802} (\bibinfo {year}
  {2025})}\BibitemShut {NoStop}%
\bibitem [{\citenamefont {Yu}\ \emph {et~al.}(2024)\citenamefont {Yu},
  \citenamefont {He}, \citenamefont {Fang}, \citenamefont {Deng},\ and\
  \citenamefont {Yuan}}]{yu2024}%
  \BibitemOpen
  \bibfield  {author} {\bibinfo {author} {\bibfnamefont {S.-T.}\ \bibnamefont
  {Yu}}, \bibinfo {author} {\bibfnamefont {M.-G.}\ \bibnamefont {He}}, \bibinfo
  {author} {\bibfnamefont {S.}~\bibnamefont {Fang}}, \bibinfo {author}
  {\bibfnamefont {Y.}~\bibnamefont {Deng}},\ and\ \bibinfo {author}
  {\bibfnamefont {Z.-S.}\ \bibnamefont {Yuan}},\ }\bibfield  {title} {\bibinfo
  {title} {Spatial optical simulator for classical statistical models},\
  }\href@noop {} {\bibfield  {journal} {\bibinfo  {journal} {Phys. Rev. Lett.}\
  }\textbf {\bibinfo {volume} {133}},\ \bibinfo {pages} {237101} (\bibinfo
  {year} {2024})}\BibitemShut {NoStop}%
\bibitem [{\citenamefont {Sun}\ \emph {et~al.}(2025)\citenamefont {Sun},
  \citenamefont {Fan}, \citenamefont {Xu}, \citenamefont {Wang},\ and\
  \citenamefont {Lin}}]{sun2025}%
  \BibitemOpen
  \bibfield  {author} {\bibinfo {author} {\bibfnamefont {Y.}~\bibnamefont
  {Sun}}, \bibinfo {author} {\bibfnamefont {W.}~\bibnamefont {Fan}}, \bibinfo
  {author} {\bibfnamefont {X.}~\bibnamefont {Xu}}, \bibinfo {author}
  {\bibfnamefont {D.-W.}\ \bibnamefont {Wang}},\ and\ \bibinfo {author}
  {\bibfnamefont {H.-Q.}\ \bibnamefont {Lin}},\ }\bibfield  {title} {\bibinfo
  {title} {Topological defects and geometrical frustration in {Fourier}
  photonic simulator},\ }\href@noop {} {\bibfield  {journal} {\bibinfo
  {journal} {Phys. Rev. Lett.}\ }\textbf {\bibinfo {volume} {135}},\ \bibinfo
  {pages} {257101} (\bibinfo {year} {2025})}\BibitemShut {NoStop}%
\bibitem [{\citenamefont {Niu}\ \emph {et~al.}(2024)\citenamefont {Niu},
  \citenamefont {Kwon}, \citenamefont {Ma}, \citenamefont {Cheng},
  \citenamefont {Ophus}, \citenamefont {Miao}, \citenamefont {Sun},
  \citenamefont {Wu}, \citenamefont {Liu}, \citenamefont {Parkin},
  \citenamefont {Won}, \citenamefont {Schmid}, \citenamefont {Ding},\ and\
  \citenamefont {Chen}}]{niu2024}%
  \BibitemOpen
  \bibfield  {author} {\bibinfo {author} {\bibfnamefont {H.}~\bibnamefont
  {Niu}}, \bibinfo {author} {\bibfnamefont {H.~Y.}\ \bibnamefont {Kwon}},
  \bibinfo {author} {\bibfnamefont {T.}~\bibnamefont {Ma}}, \bibinfo {author}
  {\bibfnamefont {Z.}~\bibnamefont {Cheng}}, \bibinfo {author} {\bibfnamefont
  {C.}~\bibnamefont {Ophus}}, \bibinfo {author} {\bibfnamefont
  {B.}~\bibnamefont {Miao}}, \bibinfo {author} {\bibfnamefont {L.}~\bibnamefont
  {Sun}}, \bibinfo {author} {\bibfnamefont {Y.}~\bibnamefont {Wu}}, \bibinfo
  {author} {\bibfnamefont {K.}~\bibnamefont {Liu}}, \bibinfo {author}
  {\bibfnamefont {S.~S.~P.}\ \bibnamefont {Parkin}}, \bibinfo {author}
  {\bibfnamefont {C.}~\bibnamefont {Won}}, \bibinfo {author} {\bibfnamefont
  {A.~K.}\ \bibnamefont {Schmid}}, \bibinfo {author} {\bibfnamefont
  {H.}~\bibnamefont {Ding}},\ and\ \bibinfo {author} {\bibfnamefont
  {G.}~\bibnamefont {Chen}},\ }\bibfield  {title} {\bibinfo {title} {Reducing
  crystal symmetry to generate out-of-plane {Dzyaloshinskii--Moriya}
  interaction},\ }\href@noop {} {\bibfield  {journal} {\bibinfo  {journal}
  {Nat. Commun.}\ }\textbf {\bibinfo {volume} {15}},\ \bibinfo {pages} {10199}
  (\bibinfo {year} {2024})}\BibitemShut {NoStop}%
\bibitem [{\citenamefont {Li}\ \emph {et~al.}(2025)\citenamefont {Li},
  \citenamefont {Wang}, \citenamefont {Hasman}, \citenamefont {Wang},\ and\
  \citenamefont {Chen}}]{li2025sidon}%
  \BibitemOpen
  \bibfield  {author} {\bibinfo {author} {\bibfnamefont {H.}~\bibnamefont
  {Li}}, \bibinfo {author} {\bibfnamefont {G.}~\bibnamefont {Wang}}, \bibinfo
  {author} {\bibfnamefont {E.}~\bibnamefont {Hasman}}, \bibinfo {author}
  {\bibfnamefont {B.}~\bibnamefont {Wang}},\ and\ \bibinfo {author}
  {\bibfnamefont {X.}~\bibnamefont {Chen}},\ }\href@noop {} {\bibinfo {title}
  {{Erd{\H{o}}s--Tur{\'a}n} photonic {Ising} machines with record-high coupling
  resolution}} (\bibinfo {year} {2025}),\ \Eprint
  {https://arxiv.org/abs/2510.01998} {arXiv:2510.01998 [physics.optics]}
  \BibitemShut {NoStop}%
\bibitem [{\citenamefont {Cotter}\ \emph {et~al.}(1990)\citenamefont {Cotter},
  \citenamefont {Drabik}, \citenamefont {Dillon},\ and\ \citenamefont
  {Handschy}}]{cotter1990}%
  \BibitemOpen
  \bibfield  {author} {\bibinfo {author} {\bibfnamefont {L.~K.}\ \bibnamefont
  {Cotter}}, \bibinfo {author} {\bibfnamefont {T.~J.}\ \bibnamefont {Drabik}},
  \bibinfo {author} {\bibfnamefont {R.~J.}\ \bibnamefont {Dillon}},\ and\
  \bibinfo {author} {\bibfnamefont {M.~A.}\ \bibnamefont {Handschy}},\
  }\bibfield  {title} {\bibinfo {title}
  {Ferroelectric-liquid-crystal/silicon-integrated-circuit spatial light
  modulator},\ }\href@noop {} {\bibfield  {journal} {\bibinfo  {journal} {Opt.
  Lett.}\ }\textbf {\bibinfo {volume} {15}},\ \bibinfo {pages} {291} (\bibinfo
  {year} {1990})}\BibitemShut {NoStop}%
\bibitem [{\citenamefont {Zhang}\ \emph {et~al.}(2014)\citenamefont {Zhang},
  \citenamefont {You},\ and\ \citenamefont {Chu}}]{zhang2014}%
  \BibitemOpen
  \bibfield  {author} {\bibinfo {author} {\bibfnamefont {Z.}~\bibnamefont
  {Zhang}}, \bibinfo {author} {\bibfnamefont {Z.}~\bibnamefont {You}},\ and\
  \bibinfo {author} {\bibfnamefont {D.}~\bibnamefont {Chu}},\ }\bibfield
  {title} {\bibinfo {title} {Fundamentals of phase-only liquid crystal on
  silicon ({LCOS}) devices},\ }\href@noop {} {\bibfield  {journal} {\bibinfo
  {journal} {Light Sci. Appl.}\ }\textbf {\bibinfo {volume} {3}},\ \bibinfo
  {pages} {e213} (\bibinfo {year} {2014})}\BibitemShut {NoStop}%
\bibitem [{\citenamefont {Conkey}\ \emph {et~al.}(2012)\citenamefont {Conkey},
  \citenamefont {Caravaca-Aguirre},\ and\ \citenamefont
  {Piestun}}]{conkey2012}%
  \BibitemOpen
  \bibfield  {author} {\bibinfo {author} {\bibfnamefont {D.~B.}\ \bibnamefont
  {Conkey}}, \bibinfo {author} {\bibfnamefont {A.~M.}\ \bibnamefont
  {Caravaca-Aguirre}},\ and\ \bibinfo {author} {\bibfnamefont {R.}~\bibnamefont
  {Piestun}},\ }\bibfield  {title} {\bibinfo {title} {High-speed scattering
  medium characterization with application to focusing light through turbid
  media},\ }\href@noop {} {\bibfield  {journal} {\bibinfo  {journal} {Opt.
  Express}\ }\textbf {\bibinfo {volume} {20}},\ \bibinfo {pages} {1733}
  (\bibinfo {year} {2012})}\BibitemShut {NoStop}%
\bibitem [{\citenamefont {Sun}\ \emph {et~al.}(2013)\citenamefont {Sun},
  \citenamefont {Timurdogan}, \citenamefont {Yaacobi}, \citenamefont
  {Hosseini},\ and\ \citenamefont {Watts}}]{sun2013}%
  \BibitemOpen
  \bibfield  {author} {\bibinfo {author} {\bibfnamefont {J.}~\bibnamefont
  {Sun}}, \bibinfo {author} {\bibfnamefont {E.}~\bibnamefont {Timurdogan}},
  \bibinfo {author} {\bibfnamefont {A.}~\bibnamefont {Yaacobi}}, \bibinfo
  {author} {\bibfnamefont {E.~S.}\ \bibnamefont {Hosseini}},\ and\ \bibinfo
  {author} {\bibfnamefont {M.~R.}\ \bibnamefont {Watts}},\ }\bibfield  {title}
  {\bibinfo {title} {Large-scale nanophotonic phased array},\ }\href@noop {}
  {\bibfield  {journal} {\bibinfo  {journal} {Nature}\ }\textbf {\bibinfo
  {volume} {493}},\ \bibinfo {pages} {195} (\bibinfo {year}
  {2013})}\BibitemShut {NoStop}%
\bibitem [{\citenamefont {Panuski}\ \emph {et~al.}(2022)\citenamefont
  {Panuski}, \citenamefont {Christen}, \citenamefont {Minkov}, \citenamefont
  {Brabec}, \citenamefont {Trajtenberg-Mills}, \citenamefont {Griffiths},
  \citenamefont {McKendry}, \citenamefont {Leake}, \citenamefont {Coleman},
  \citenamefont {Tran}, \citenamefont {Dong}, \citenamefont {Zimmermann},
  \citenamefont {Raniwala},\ and\ \citenamefont {Englund}}]{panuski2022}%
  \BibitemOpen
  \bibfield  {author} {\bibinfo {author} {\bibfnamefont {C.~L.}\ \bibnamefont
  {Panuski}}, \bibinfo {author} {\bibfnamefont {I.}~\bibnamefont {Christen}},
  \bibinfo {author} {\bibfnamefont {M.}~\bibnamefont {Minkov}}, \bibinfo
  {author} {\bibfnamefont {C.~J.}\ \bibnamefont {Brabec}}, \bibinfo {author}
  {\bibfnamefont {S.}~\bibnamefont {Trajtenberg-Mills}}, \bibinfo {author}
  {\bibfnamefont {A.~D.}\ \bibnamefont {Griffiths}}, \bibinfo {author}
  {\bibfnamefont {J.~J.~D.}\ \bibnamefont {McKendry}}, \bibinfo {author}
  {\bibfnamefont {G.~L.}\ \bibnamefont {Leake}}, \bibinfo {author}
  {\bibfnamefont {D.~J.}\ \bibnamefont {Coleman}}, \bibinfo {author}
  {\bibfnamefont {C.}~\bibnamefont {Tran}}, \bibinfo {author} {\bibfnamefont
  {M.}~\bibnamefont {Dong}}, \bibinfo {author} {\bibfnamefont {M.}~\bibnamefont
  {Zimmermann}}, \bibinfo {author} {\bibfnamefont {H.}~\bibnamefont
  {Raniwala}},\ and\ \bibinfo {author} {\bibfnamefont {D.}~\bibnamefont
  {Englund}},\ }\bibfield  {title} {\bibinfo {title} {A full degree-of-freedom
  spatiotemporal light modulator},\ }\href@noop {} {\bibfield  {journal}
  {\bibinfo  {journal} {Nat. Photonics}\ }\textbf {\bibinfo {volume} {16}},\
  \bibinfo {pages} {834} (\bibinfo {year} {2022})}\BibitemShut {NoStop}%
\bibitem [{\citenamefont {Trajtenberg-Mills}\ \emph {et~al.}(2026)\citenamefont
  {Trajtenberg-Mills}, \citenamefont {Elkabbash}, \citenamefont {Brabec},
  \citenamefont {Panuski},\ and\ \citenamefont {Englund}}]{trajtenberg2026}%
  \BibitemOpen
  \bibfield  {author} {\bibinfo {author} {\bibfnamefont {S.}~\bibnamefont
  {Trajtenberg-Mills}}, \bibinfo {author} {\bibfnamefont {M.}~\bibnamefont
  {Elkabbash}}, \bibinfo {author} {\bibfnamefont {C.~J.}\ \bibnamefont
  {Brabec}}, \bibinfo {author} {\bibfnamefont {C.~L.}\ \bibnamefont
  {Panuski}},\ and\ \bibinfo {author} {\bibfnamefont {D.~R.}\ \bibnamefont
  {Englund}},\ }\bibfield  {title} {\bibinfo {title} {{LNoS}: lithium
  niobate-on-silicon spatial light modulator},\ }\href@noop {} {\bibfield
  {journal} {\bibinfo  {journal} {Optica}\ }\textbf {\bibinfo {volume} {13}},\
  \bibinfo {pages} {707} (\bibinfo {year} {2026})}\BibitemShut {NoStop}%
\bibitem [{\citenamefont {Shastri}\ \emph {et~al.}(2021)\citenamefont
  {Shastri}, \citenamefont {Tait}, \citenamefont {Ferreira~de Lima},
  \citenamefont {Pernice}, \citenamefont {Bhaskaran}, \citenamefont {Wright},\
  and\ \citenamefont {Prucnal}}]{shastri2021}%
  \BibitemOpen
  \bibfield  {author} {\bibinfo {author} {\bibfnamefont {B.~J.}\ \bibnamefont
  {Shastri}}, \bibinfo {author} {\bibfnamefont {A.~N.}\ \bibnamefont {Tait}},
  \bibinfo {author} {\bibfnamefont {T.}~\bibnamefont {Ferreira~de Lima}},
  \bibinfo {author} {\bibfnamefont {W.~H.~P.}\ \bibnamefont {Pernice}},
  \bibinfo {author} {\bibfnamefont {H.}~\bibnamefont {Bhaskaran}}, \bibinfo
  {author} {\bibfnamefont {C.~D.}\ \bibnamefont {Wright}},\ and\ \bibinfo
  {author} {\bibfnamefont {P.~R.}\ \bibnamefont {Prucnal}},\ }\bibfield
  {title} {\bibinfo {title} {Photonics for artificial intelligence and
  neuromorphic computing},\ }\href@noop {} {\bibfield  {journal} {\bibinfo
  {journal} {Nat. Photonics}\ }\textbf {\bibinfo {volume} {15}},\ \bibinfo
  {pages} {102} (\bibinfo {year} {2021})}\BibitemShut {NoStop}%
\bibitem [{\citenamefont {McMahon}(2023)}]{mcmahon2023}%
  \BibitemOpen
  \bibfield  {author} {\bibinfo {author} {\bibfnamefont {P.~L.}\ \bibnamefont
  {McMahon}},\ }\bibfield  {title} {\bibinfo {title} {The physics of optical
  computing},\ }\href@noop {} {\bibfield  {journal} {\bibinfo  {journal} {Nat.
  Rev. Phys.}\ }\textbf {\bibinfo {volume} {5}},\ \bibinfo {pages} {717}
  (\bibinfo {year} {2023})}\BibitemShut {NoStop}%
\end{thebibliography}%
\emergencystretch=1.2em

\let\addcontentsline\origaddcontentsline

\onecolumngrid
\clearpage
\clearpage
\setcounter{page}{1}
\renewcommand{\thepage}{S\arabic{page}}
\fontsize{10.95}{13.8}\selectfont

\begin{center}
{\large\bfseries \SMTitle\par}
\vspace{0.6em}
{\normalsize \AuthorListPlain\par}
\vspace{0.25em}
{\small\itshape \AffiliationPlain\par}
{\footnotesize \EmailPlain\par}
\end{center}
\vspace{0.35em}

\setcounter{section}{0}
\setcounter{subsection}{0}
\setcounter{equation}{0}
\setcounter{figure}{0}
\setcounter{table}{0}
\setcounter{siref}{0}
\setcounter{secnumdepth}{2}

\renewcommand{\thesection}{\arabic{section}}
\renewcommand{\thesubsection}{\arabic{section}.\arabic{subsection}}
\renewcommand{\theequation}{S\arabic{equation}}
\renewcommand{\thefigure}{\arabic{figure}}
\renewcommand{\figurename}{Supplementary Fig.}
\renewcommand{\theHsection}{SuppNote.\arabic{section}}
\renewcommand{\theHsubsection}{SuppNote.\arabic{section}.\arabic{subsection}}
\renewcommand{\theHequation}{S\arabic{equation}}
\renewcommand{\theHfigure}{SuppFig.\arabic{figure}}

\setlength{\parindent}{1.5em}
\setlength{\parskip}{0pt}

\tableofcontents
\addtocontents{toc}{\protect\setcounter{tocdepth}{2}}
\vspace{0.3em}

\phantomsection\label{sec:s1}
\section*{1. Experimental Setup and Observables}

\phantomsection\label{sec:s1_setup}
\subsection*{Optical layout and wavefront partitioning}

\begin{figure}[!htbp]
\centering
\includegraphics[width=0.73\textwidth,trim=4pt 4pt 18pt 4pt,clip]{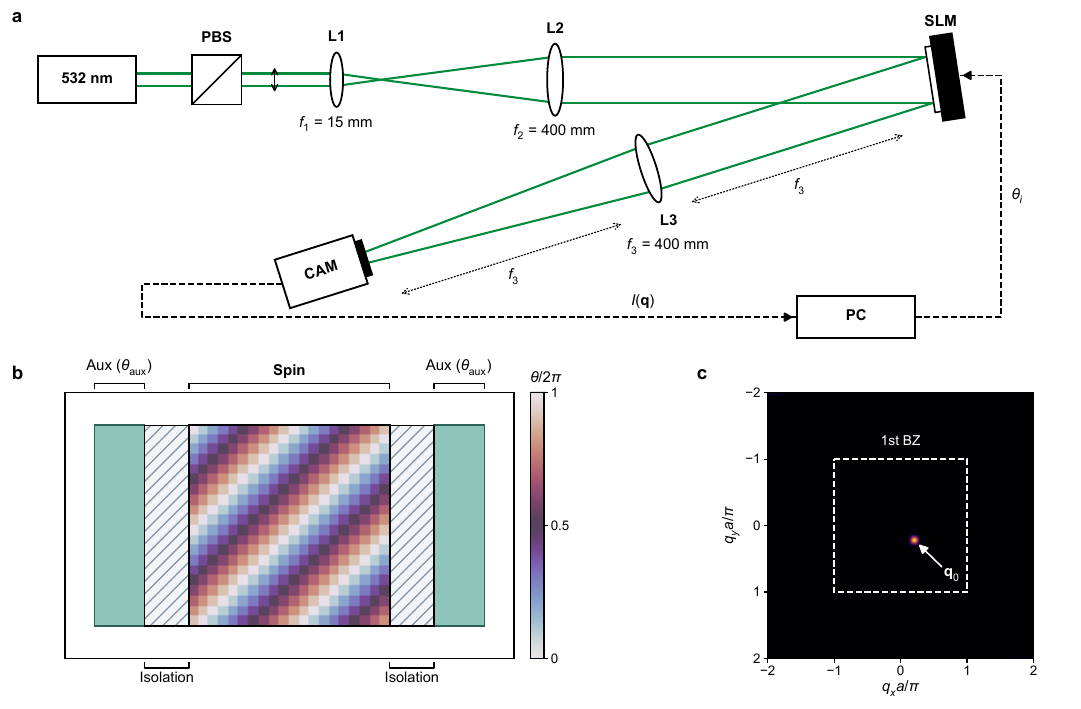}
\caption{\textbf{2\textit{f} Fourier-optical platform and SLM wavefront partitioning.} \figpanel{a}, Top-view schematic of the optical setup. \figpanel{b}, SLM wavefront layout showing the central $20 \times 20$ spin array (Spin) separated from the flanking auxiliary reference strips (Aux) by zero-amplitude isolation bands (Isolation). \figpanel{c}, Measured focal-plane intensity $I(\mathbf{q})$ of a zero-field two-period chiral helix ($D/J = \tan(\pi/5)$) in the first-order diffraction window: the white dashed square marks the first Brillouin zone (1st BZ), and $\mathbf{q}_0$ indicates the helical diffraction peak.}
\label{fig:s1}
\end{figure}

The experiment uses a continuous-wave laser at $\lambda_{\mathrm{opt}} = 532\ \mathrm{nm}$ (Supplementary Fig.~\ref{fig:s1}\figpanel{a}). A polarizing beam splitter (PBS) aligns the linear polarization with the liquid-crystal director of the spatial light modulator (SLM) for phase-only modulation. Achromatic lenses $\mathrm{L1}$ ($f_1 = 15\ \mathrm{mm}$) and $\mathrm{L2}$ ($f_2 = 400\ \mathrm{mm}$) expand and collimate the beam onto the reflective phase-only SLM (Santec, SLM-210). After linear calibration at $532\ \mathrm{nm}$ over $0\text{--}2\pi$, each spin angle $\theta_i \in [0, 2\pi)$ is quantized into $M = 256$ levels $c_i \in \{0, 1, \dots, 255\}$ ($\theta_i = 2\pi c_i / M$). Wavefront aberrations and illumination non-uniformity are pre-compensated directly on the SLM via in situ differentiable complex-field calibration~\scite{zhou2026}.

The modulated beam passes through a Fourier lens $\mathrm{L3}$ ($f_3 = 400\ \mathrm{mm}$) onto a cooled monochrome CMOS camera (Toupcam, ATR533M) at normal incidence. With the SLM and camera at the front and back focal planes of $\mathrm{L3}$, the camera records the diffraction intensity $I(\mathbf{q})$ and sends it to a host computer. The host computes the mask-weighted integrals and zero-frequency differential signal, updates the spin phases via the QHPS algorithm, and writes them back to the SLM in a room-temperature closed loop.

The SLM wavefront is partitioned symmetrically into three regions (Supplementary Fig.~\ref{fig:s1}\figpanel{b}): a central $20 \times 20$ spin array (Spin) of lattice constant $a$ and two flanking auxiliary reference strips (Aux) at phase $\theta_{\mathrm{aux}} \in \{\alpha, \alpha + \pi\}$. Zero-amplitude isolation bands (Isolation) wider than the maximum coupling range separate Spin from Aux. Identical diagonal blazed gratings are applied to Spin and Aux (none on Isolation) so that the modulated light diffracts into the first-order window well away from the unmodulated zeroth-order reflection (Supplementary Fig.~\ref{fig:s1}\figpanel{c}).

\phantomsection\label{sec:s1_obs}
\subsection*{Definitions of observables}

\begin{enumerate}
\item \textbf{Lattice and wrapped phase}: We consider an $N = N_x N_y = 400$ ($N_x = N_y = 20$) open-boundary square lattice with site coordinates $\mathbf{r}_i$ and principal-value wrapping $\wrap(\psi) = \arg(\ee^{\ii\psi}) \in (-\pi, \pi]$.

\item \textbf{Power spectrum and wavevector deviation}: The complex-phasor power spectrum $P_+(\mathbf{q})$, single-peak coherence $P_{\max}$, and deviation $\Delta q\,a$ of the measured peak wavevector $\mathbf{q}_{\mathrm{peak}}$ from the theoretical wavevector $\mathbf{q}_0$ are defined as
\begin{gather}
P_+(\mathbf{q}) = \frac{1}{N^2}\left\lvert \sum_{j=1}^{N} s_j\,\ee^{-\ii\mathbf{q}\cdot\mathbf{r}_j} \right\rvert^2 \in [0, 1], \qquad P_{\max} = \max_{\mathbf{q}\in\mathrm{BZ}} P_+(\mathbf{q}), \label{eq:s1} \\
\Delta q\,a = a\lVert \mathbf{q}_{\mathrm{peak}} - \mathbf{q}_0 \rVert_{\mathrm{BZ}} = \min_{\mathbf{G}\in\frac{2\pi}{a}\mathbb{Z}^2} a\lVert \mathbf{q}_{\mathrm{peak}} - \mathbf{q}_0 + \mathbf{G} \rVert_2, \label{eq:s2}
\end{gather}
where the subscript ``+'' distinguishes opposite helical handedness at $+\mathbf{q}$ and $-\mathbf{q}$.

\item \textbf{Chiral order parameter}: Averaging $\sin(\theta_{i+\hat{\mathbf{e}}_\mu} - \theta_i)$ over the $N_\mu$ nearest-neighbor bonds along lattice axis $\mu \in \{x, y\}$ (unit vector $\hat{\mathbf{e}}_\mu$) gives
\begin{equation}
\label{eq:s3}
\kappa_\mu = \frac{1}{N_\mu} \sum_{(i \to i+\hat{\mathbf{e}}_\mu)} \sin(\theta_{i+\hat{\mathbf{e}}_\mu} - \theta_i) \in [-1, 1].
\end{equation}

\item \textbf{Topological defects and mean winding number}: Wrapping nearest-neighbor phase differences onto $(-\pi, \pi]$ and summing counterclockwise around the boundary $\partial p$ of each elementary plaquette $p$ defines the plaquette vortex charge $v_p$ and total defect count $N_{\mathrm{def}}$~\scite{kt1973}:
\begin{equation}
\label{eq:s4}
v_p = \frac{1}{2\pi} \sum_{(i \to j)\in\partial p} \wrap(\theta_j - \theta_i) \in \{-1, 0, +1\}, \qquad N_{\mathrm{def}} = \sum_p \lvert v_p \rvert.
\end{equation}
Summing $\wrap(\theta_{i+\hat{\mathbf{e}}_\mu} - \theta_i)$ along a row or column, dividing by $2\pi$, and averaging over all rows and columns (diagonal helices) or over all rows (axial next-nearest-neighbor model along $x$) yields the mean winding number $N_{\mathrm{turn}}$.

\item \textbf{Field-induced magnetization and circular statistics}: The complex magnetization $m$, field-aligned component $m_\parallel$, and aligned spin fraction $f_\parallel = N^{-1}\#\{i : \cos(\theta_i - \alpha) > 0.7\}$ are
\begin{equation}
\label{eq:s5}
m = m_x + \ii m_y = \frac{1}{N}\sum_{i=1}^{N} \ee^{\ii\theta_i} = \lvert m \rvert\,\ee^{\ii\psi_m}, \qquad m_\parallel = \Re\!\left(m\,\ee^{-\ii\alpha}\right) = \frac{1}{N}\sum_{i=1}^{N}\cos(\theta_i - \alpha).
\end{equation}
The circular mean and circular standard deviation of the final angular deviation $\delta = \wrap(\psi_m - \alpha)$ follow standard directional statistics~\scite{mardia2000}.
\end{enumerate}

\supnote{sec:s2}{Fourier-Optical Gauge Coupling and Pixel Envelope Compensation}

\subsection{Fourier-optical principle of gauge coupling}
\label{sec:s2_gauge}

In the planar chiral XY Hamiltonian (Eq.~\eqref{eq:main1} of the main text), symmetric exchange $J_{ij} = J_{ji}$, out-of-plane DM coupling $D_{ij} = -D_{ji}$, and the Hermitian matrix $\mathcal{C}_{ij} = J_{ij} - \ii D_{ij}$ give the two-body energy (with $\Delta\theta_{ij} = \theta_j - \theta_i$, counting each pair $i < j$ once):
\begin{equation}
\label{eq:s6}
E_{\mathrm{EX}} + E_{\mathrm{DM}} = -\frac{1}{2}\sum_{i\neq j} s_i^*\,\mathcal{C}_{ij}\,s_j = -\sum_{i<j}\bigl(J_{ij}\cos\Delta\theta_{ij} + D_{ij}\sin\Delta\theta_{ij}\bigr).
\end{equation}

On the SLM plane, each site $\mathbf{r}_j$ occupies a square pixel of side $w$ ($w = a$ at full fill factor) encoding the complex phasor $s_j = \ee^{\ii\theta_j}$. After removing the carrier shift of the blazed grating, $2f$ Fourier transformation by $\mathrm{L3}$ (focal length $f_3$) maps focal-plane coordinates $\mathbf{X}$ onto wavevectors $\mathbf{q} = \frac{2\pi}{\lambda_{\mathrm{opt}} f_3}\mathbf{X}$. By the convolution theorem, the diffraction intensity factors into a single-pixel envelope and the structure factor ($\sinc(t) = \sin(t)/t$)~\scite{goodman2017}:
\begin{equation}
\label{eq:s7}
\begin{gathered}
I(\mathbf{q}) = I_0\,G_{\mathrm{pix}}(\mathbf{q})\,S(\mathbf{q}), \\
G_{\mathrm{pix}}(\mathbf{q}) = \sinc^2\!\left(\frac{q_x w}{2}\right)\sinc^2\!\left(\frac{q_y w}{2}\right), \qquad S(\mathbf{q}) = \left\lvert \sum_{j=1}^{N} s_j\,\ee^{-\ii\mathbf{q}\cdot\mathbf{r}_j} \right\rvert^2,
\end{gathered}
\end{equation}
where $I_0$ is a constant set by laser power and detector gain.

Let $G(\mathbf{r})$ denote the real-space complex spin autocorrelation function, whose correlation weight at lattice displacement $\mathbf{d}$ is $\sum_i s_i^* s_{i+\mathbf{d}}$ (obeying $G(-\mathbf{r}) = G^*(\mathbf{r})$). By the Wiener--Khinchin theorem, dividing out the pixel envelope yields $S(\mathbf{q})$ as the forward Fourier transform of $G(\mathbf{r})$:
\begin{equation}
\label{eq:s8}
S(\mathbf{q}) = \int G(\mathbf{r})\,\ee^{-\ii\mathbf{q}\cdot\mathbf{r}}\,\dd^2\mathbf{r} = \mathcal{F}\{G\}(\mathbf{q}).
\end{equation}
For continuous-phase spins, a nonzero imaginary part $\Im G(\mathbf{r})$ breaks inversion symmetry ($S(-\mathbf{q}) \neq S(\mathbf{q})$). Symmetric exchange correlations $\Re G(\mathbf{r})$ and antisymmetric DM correlations $\Im G(\mathbf{r})$ therefore map onto the even and odd components of $S(\mathbf{q})$.

For a reciprocal-space mask $W(\mathbf{q})$ with inverse transform $u(\mathbf{r}) = \mathcal{F}^{-1}\{W\}(\mathbf{r}) = \frac{1}{(2\pi)^2}\int W(\mathbf{q})\,\ee^{\ii\mathbf{q}\cdot\mathbf{r}}\,\dd^2\mathbf{q}$, the convolution theorem and Plancherel's identity give (using $u(-\mathbf{r}) = \frac{1}{(2\pi)^2}\mathcal{F}\{W\}(\mathbf{r})$)
\begin{equation}
\label{eq:s11}
\frac{1}{(2\pi)^2}\int S(\mathbf{q})\,W(\mathbf{q})\,\dd^2\mathbf{q} = \frac{1}{(2\pi)^2}\int G(\mathbf{r})\,\mathcal{F}\{W\}(\mathbf{r})\,\dd^2\mathbf{r}.
\end{equation}
Because $G(-\mathbf{r}) = G^*(\mathbf{r})$, $\Re G(\mathbf{r})$ is even and $\Im G(\mathbf{r})$ is odd. To extract the exchange or DM correlation at any displacement $\mathbf{d} > \mathbf{0}$, we construct an even real kernel $\mathcal{C}_{\mathrm{EX}}^{(\mathbf{d})}(\mathbf{r}) = \delta(\mathbf{r}-\mathbf{d}) + \delta(\mathbf{r}+\mathbf{d})$ or an odd purely imaginary kernel $\mathcal{C}_{\mathrm{DM}}^{(\mathbf{d})}(\mathbf{r}) = -\ii\bigl[\delta(\mathbf{r}-\mathbf{d}) - \delta(\mathbf{r}+\mathbf{d})\bigr]$. Both obey $\mathcal{C}(-\mathbf{r}) = \mathcal{C}^*(\mathbf{r})$, so their inverse Fourier transforms are real-valued cosine and sine masks that isolate each component via Eq.~\eqref{eq:s11}:
\begin{equation}
\label{eq:s12}
\begin{gathered}
\mathcal{C}_{\mathrm{EX}}^{(\mathbf{d})}(\mathbf{r}) = \delta(\mathbf{r}-\mathbf{d}) + \delta(\mathbf{r}+\mathbf{d}) \Rightarrow \int G(\mathbf{r})\,\mathcal{C}_{\mathrm{EX}}^{(\mathbf{d})}(\mathbf{r})\,\dd^2\mathbf{r} = 2\Re G(\mathbf{d}), \;\; W_{\mathrm{EX}}^{(\mathbf{d})}(\mathbf{q}) = 2\cos(\mathbf{q}\cdot\mathbf{d}), \\
\mathcal{C}_{\mathrm{DM}}^{(\mathbf{d})}(\mathbf{r}) = -\ii\bigl[\delta(\mathbf{r}-\mathbf{d}) - \delta(\mathbf{r}+\mathbf{d})\bigr] \Rightarrow \int G(\mathbf{r})\,\mathcal{C}_{\mathrm{DM}}^{(\mathbf{d})}(\mathbf{r})\,\dd^2\mathbf{r} = 2\Im G(\mathbf{d}), \;\; W_{\mathrm{DM}}^{(\mathbf{d})}(\mathbf{q}) = 2\sin(\mathbf{q}\cdot\mathbf{d}).
\end{gathered}
\end{equation}
Any translation-invariant Hermitian coupling kernel $\mathcal{C}(\mathbf{r}) = \sum_{\mathbf{d}>0}\bigl[J(\mathbf{d})\mathcal{C}_{\mathrm{EX}}^{(\mathbf{d})}(\mathbf{r}) + D(\mathbf{d})\mathcal{C}_{\mathrm{DM}}^{(\mathbf{d})}(\mathbf{r})\bigr]$ transforms into a real mask $W(\mathbf{q}) = W_{\mathrm{EX}}(\mathbf{q}) + W_{\mathrm{DM}}(\mathbf{q})$ and gives crosstalk-free parallel readout of both channels:
\begin{equation}
\label{eq:s13}
\begin{gathered}
W(\mathbf{q}) = 2\sum_{\mathbf{d}>0} \Bigl[J(\mathbf{d})\cos(\mathbf{q}\cdot\mathbf{d}) + D(\mathbf{d})\sin(\mathbf{q}\cdot\mathbf{d})\Bigr] = W_{\mathrm{EX}}(\mathbf{q}) + W_{\mathrm{DM}}(\mathbf{q}), \\
E_{\mathrm{EX}} = -\frac{1}{2(2\pi)^2}\int S(\mathbf{q})\,W_{\mathrm{EX}}(\mathbf{q})\,\dd^2\mathbf{q}, \qquad E_{\mathrm{DM}} = -\frac{1}{2(2\pi)^2}\int S(\mathbf{q})\,W_{\mathrm{DM}}(\mathbf{q})\,\dd^2\mathbf{q},
\end{gathered}
\end{equation}
where $\mathbf{d} > \mathbf{0}$ counts one representative displacement from each pair $\{\mathbf{d}, -\mathbf{d}\}$.

\subsection{Pixel diffraction envelope compensation}
\label{sec:s2_envelope}

\begin{figure}[!htbp]
\centering
\includegraphics[width=0.82\textwidth,trim=4pt 9pt 48pt 9pt,clip]{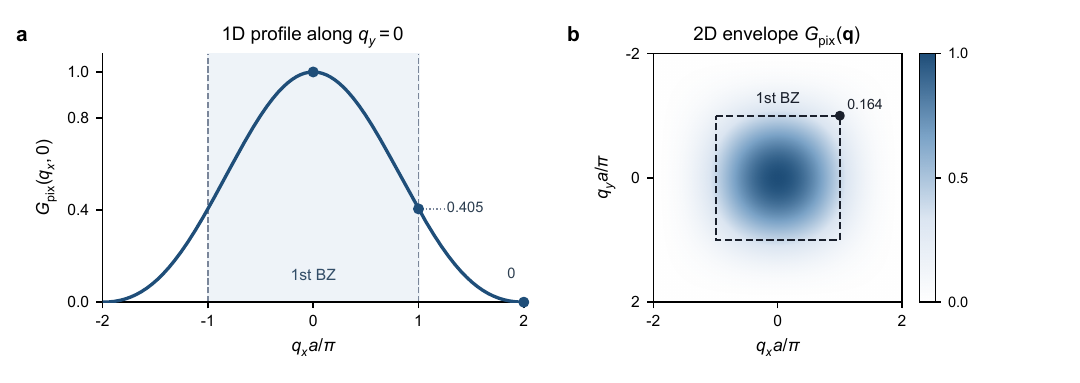}
\caption{\textbf{Reciprocal-space distribution of the finite-pixel diffraction envelope.} \figpanel{a}, One-dimensional profile $G_{\mathrm{pix}}(q_x, 0) = \sinc^2(q_x a/2)$ along $q_y = 0$ (full fill factor $w = a$); shading marks the first Brillouin zone. \figpanel{b}, Two-dimensional envelope $G_{\mathrm{pix}}(\mathbf{q})$, with the black dashed square marking the first Brillouin zone.}
\label{fig:s2}
\end{figure}

As shown in Eq.~\eqref{eq:s7}, the camera intensity $I(\mathbf{q})$ is weighted by the square-pixel diffraction envelope $G_{\mathrm{pix}}(\mathbf{q}) = \sinc^2(q_x a/2)\,\sinc^2(q_y a/2)$ ($w = a$; Supplementary Fig.~\ref{fig:s2}). Integrating raw diffraction patterns with uncompensated masks attenuates large wavevectors and biases the relative coupling weights, whereas dividing by $G_{\mathrm{pix}}(\mathbf{q})$ near envelope zeros amplifies high-frequency noise. We therefore pre-compensate the digital masks by dividing out $G_{\mathrm{pix}}(\mathbf{q})$. Because $G_{\mathrm{pix}}(\mathbf{q})$ depends only on the fixed SLM pixel geometry and $2f$ optics, this compensation is computed once before the experiments without real-time recalibration.

\supnote{sec:s3}{Phase-Anchored Two-Frame Differential Readout of the In-Plane Zeeman Field}

To measure the orientation-dependent Zeeman energy $E_{\mathrm{Z}} = -h\sum_{j=1}^{N}\cos(\theta_j - \alpha)$ despite the global phase invariance of $S(\mathbf{q})$, we place auxiliary reference strips symmetrically beside the spin array (Supplementary Fig.~\ref{fig:s1}\figpanel{b}) and isolate $E_{\mathrm{Z}}$ via two-frame antiphase interferometry near zero frequency.

The reference strips carry an effective complex amplitude
\begin{equation}
\label{eq:s14}
s_0 = u_0\,\ee^{\ii\alpha},
\end{equation}
where $u_0 > 0$ and $\alpha$ set the reference scale and orientation for $\mathbf{h} = h(\cos\alpha, \sin\alpha)^{\mathsf{T}}$. Any static path-length phase offset between Spin and Aux is calibrated to zero during setup. Switching the reference phase sequentially between $\theta_{\mathrm{aux}} = \alpha$ ($+s_0$) and $\alpha + \pi$ ($-s_0$) produces focal-plane amplitudes $U_{\pm}(\mathbf{q})$. At $\mathbf{q} = \mathbf{0}$, all spatial phase factors equal unity, so the total amplitude reduces to the sum of the complex magnetization $N m = \sum_{j=1}^{N} s_j$ and $s_0$:
\begin{equation}
\label{eq:s15}
\begin{gathered}
U_{\pm}(\mathbf{q}) = \sum_{j=1}^{N} s_j\,\ee^{-\ii\mathbf{q}\cdot\mathbf{r}_j} \pm s_0\,\ee^{-\ii\mathbf{q}\cdot\mathbf{r}_0}, \\
U_{\pm}(\mathbf{0}) = N m \pm s_0.
\end{gathered}
\end{equation}
Subtracting the integrated intensities $I_{\pm} = \int_{\Omega_0} \lvert U_{\pm}(\mathbf{q})\rvert^2\,\dd^2\mathbf{q}$ over a small zero-frequency neighborhood $\Omega_0$ cancels both the spin self-interference $\lvert N m \rvert^2$ and the reference background $\lvert s_0 \rvert^2$, leaving the linear cross-term:
\begin{equation}
\label{eq:s16}
\begin{gathered}
I_{\pm} \propto \lvert N m \pm s_0 \rvert^2 = \lvert N m \rvert^2 + \lvert s_0 \rvert^2 \pm 2\Re\!\left(s_0^* N m\right), \\
I_{+} - I_{-} \propto 4\Re\!\left(s_0^* \sum_{j=1}^{N} s_j\right).
\end{gathered}
\end{equation}
Substituting $s_j = \ee^{\ii\theta_j}$ and $s_0 = u_0\,\ee^{\ii\alpha}$ shows that $E_{\mathrm{Z}}$ is directly proportional to the zero-frequency differential intensity:
\begin{equation}
\label{eq:s17}
\begin{gathered}
I_{+} - I_{-} \propto 4 u_0 \sum_{j=1}^{N}\cos(\theta_j - \alpha) = \frac{4 u_0}{h}\sum_{j=1}^{N}\mathbf{h}\cdot\mathbf{S}_j, \\
E_{\mathrm{Z}} = -\sum_{j=1}^{N}\mathbf{h}\cdot\mathbf{S}_j \propto I_{-} - I_{+}.
\end{gathered}
\end{equation}

Because the zero-amplitude isolation bands exceed the maximum coupling range, Spin--Aux cross-correlations lie outside all active two-body couplings. The reference self-intensity does not depend on $\boldsymbol{\theta}$; it adds only a constant offset to $W_{\mathrm{EX}}$ and vanishes identically in $W_{\mathrm{DM}}$ by left--right symmetry. Unlike ``ghost-spin'' schemes that mix external fields into pairwise couplings~\scitepair{luo2023_si}{sakabe2023_si}, this decoupled geometry allows independent linear tuning of $h$ and $\alpha$ without recalibrating the coupling matrix or modifying the optics, and zero-field runs require only one exposure.

\supnote{sec:s4}{Three-Channel Optical Energy Calibration}

\begin{figure}[!htbp]
\centering
\includegraphics[width=0.78\textwidth,trim=4pt 6pt 6pt 2pt,clip]{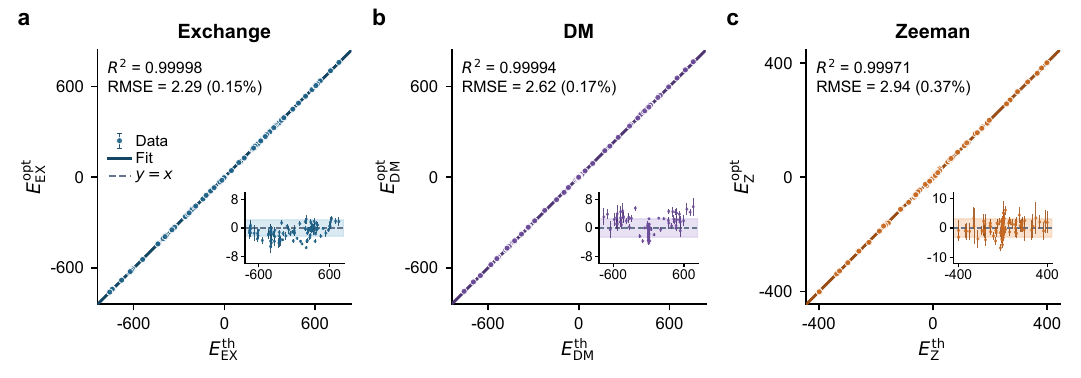}
\caption{\textbf{Three-channel optical energy calibration.} \figpanel{a--c}, Measured versus theoretical energies for the exchange, DM, and Zeeman channels across $100$ out-of-sample configurations ($\alpha = -\pi/4$; points, mean $\pm\ \mathrm{s.d.}$ over $n = 5$ runs; solid lines, linear fits; dashed lines, $y = x$). Insets show residuals and $\pm\mathrm{RMSE}$ bands.}
\label{fig:s3}
\end{figure}

We calibrated the exchange, DM, and Zeeman channels across $100$ out-of-sample $20 \times 20$ spin configurations spanning the full dynamic range at $\alpha = -\pi/4$ ($n = 5$ independent calibration runs; Supplementary Fig.~\ref{fig:s3}). All three channels scale linearly with the theoretical Hamiltonian energies ($R^2 > 0.9997$), with full-scale relative root-mean-square errors (RMSE) of $0.15\%$ (EX), $0.17\%$ (DM), and $0.37\%$ (Zeeman).

\supnote{sec:s5}{Principle of the QHPS Annealing Algorithm and Zero-Field Convergence}

\subsection{Subblock single-harmonic law and detailed balance}
\label{sec:s5_qhps}

\begin{figure}[!htbp]
\centering
\includegraphics[width=0.78\textwidth,trim=4pt 6pt 32pt 8pt,clip]{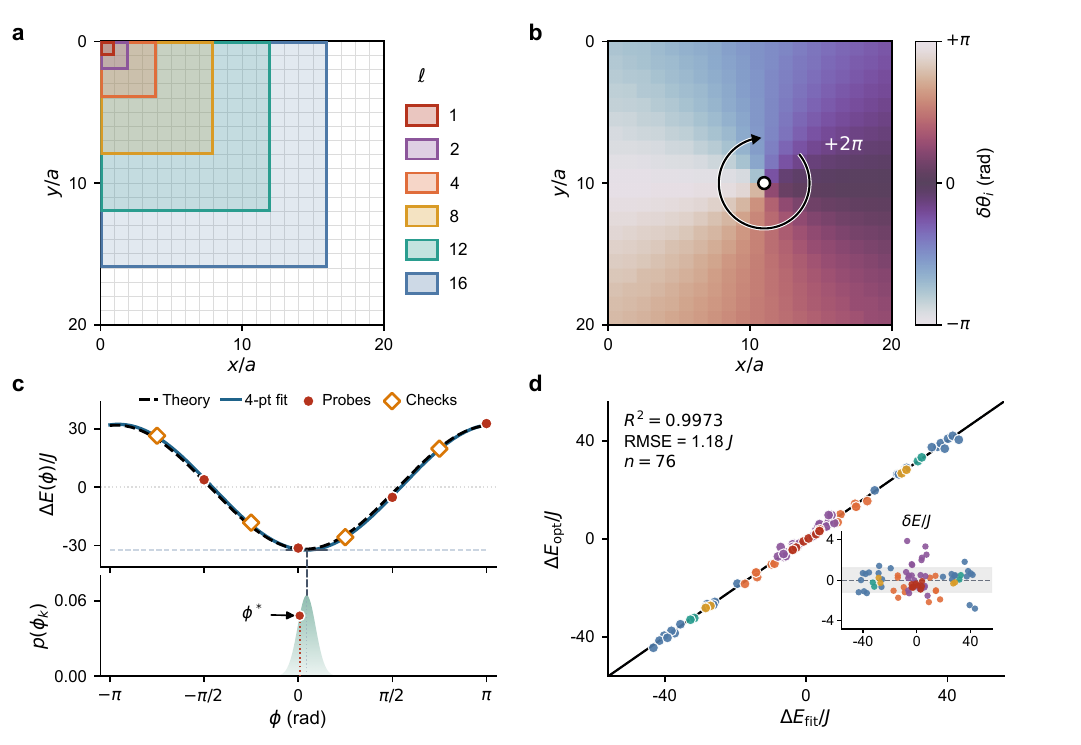}
\caption{\textbf{Hardware validation of the QHPS annealing algorithm.} \figpanel{a}, Nested square subblocks $\ell \in \{1, 2, 4, 8, 12, 16\}$ (colors match~\figpanel{d}). \figpanel{b}, Quantized $+2\pi$ vortex phase increment $\delta\theta_i$ (white dot marks plaquette center). \figpanel{c}, Large-block rotation ($\ell = 16$, $T/J = 0.74$) showing four-point harmonic fit, exact curve, check points (top), and the $256$-level conditional Boltzmann distribution with sampled angle $\phi^*$ (bottom). \figpanel{d}, Directly measured $\Delta E_{\mathrm{opt}}/J$ versus reconstructed $\Delta E_{\mathrm{fit}}/J$ across all six block sizes ($n = 76$ check points), with residual inset (shading marks $\pm\ \mathrm{s.d.}$).}
\label{fig:s4}
\end{figure}

In each step of the QHPS loop (main text, Fig.~\ref{fig:fig2}\figpanel{a,b}), the algorithm randomly selects between multiscale square-subblock quadrature heat-bath updates ($75\%$) and symmetric topological vortex phase slips ($25\%$; Supplementary Fig.~\ref{fig:s4}\figpanel{a,b}).

Selecting a square subblock $B$ of side length $\ell \in \{1, 2, 4, 8, 12, 16\}$ (where $f_i = 1$ for $i \in B$ and $f_i = 0$ otherwise) and rotating all spins in $B$ synchronously by $\phi$ ($\theta_i(\phi) = \theta_i + f_i\phi$) leaves all bonds wholly inside or wholly outside $B$ invariant ($f_j - f_i = 0$). Only boundary-crossing couplings and interior Zeeman terms vary with $\phi$:
\begin{equation}
\label{eq:s18}
\begin{gathered}
-K_{ij}\cos(\Delta\theta_{ij} - A_{ij} - \phi) = -\bigl[K_{ij}\cos(\Delta\theta_{ij} - A_{ij})\bigr]\cos\phi - \bigl[K_{ij}\sin(\Delta\theta_{ij} - A_{ij})\bigr]\sin\phi, \\
-h\cos(\theta_i - \alpha + \phi) = -\bigl[h\cos(\theta_i - \alpha)\bigr]\cos\phi + \bigl[h\sin(\theta_i - \alpha)\bigr]\sin\phi.
\end{gathered}
\end{equation}
Grouping the invariant terms into $E_0$ and the $\cos\phi$ and $\sin\phi$ coefficients into $E_{\mathrm{c}}$ and $E_{\mathrm{s}}$ gives an exact single-harmonic sinusoidal law. Measuring the optical energy at four quadrature angles $\phi_{\mathrm{p}} \in \{0, \pi, +\pi/2, -\pi/2\}$ determines $(E_{\mathrm{c}}, E_{\mathrm{s}})$ analytically:
\begin{equation}
\label{eq:s19}
\begin{gathered}
E(\phi) = E_0 + E_{\mathrm{c}}\cos\phi + E_{\mathrm{s}}\sin\phi, \\
E_{\mathrm{c}} = \frac{E_{\mathrm{opt}}(0) - E_{\mathrm{opt}}(\pi)}{2}, \qquad E_{\mathrm{s}} = \frac{E_{\mathrm{opt}}(+\tfrac{\pi}{2}) - E_{\mathrm{opt}}(-\tfrac{\pi}{2})}{2}.
\end{gathered}
\end{equation}
The subblock energy swing $\sqrt{E_{\mathrm{c}}^2 + E_{\mathrm{s}}^2}$ grows with subblock perimeter $4\ell$ (and area $\ell^2$ under an external field), lifting large-subblock signals above the readout noise floor. For independent zero-mean readout noise of variance $\sigma_E^2$, both $E_{\mathrm{c}}$ and $E_{\mathrm{s}}$ have variance $\sigma_E^2/2$, so the noise standard deviation of $\Delta E_{\mathrm{fit}}(\phi) = E_{\mathrm{c}}\cos\phi + E_{\mathrm{s}}\sin\phi$ is reduced uniformly by $1/\sqrt{2}$ across the $2\pi$ period.

For a target Boltzmann distribution $\pi(\boldsymbol{\theta}) = \exp[-\mathcal{H}(\boldsymbol{\theta})/T]/Z$ ($k_{\mathrm{B}} = 1$), sampling $\phi^*$ from the conditional probabilities $p_k$ across all $M = 256$ discrete angles $\phi_k = 2\pi k/M$ maps $\boldsymbol{\theta}$ to $\boldsymbol{\theta}' = (\boldsymbol{\theta} + \phi^*\mathbf{f}) \bmod 2\pi$. Because $\boldsymbol{\theta}$ and $\boldsymbol{\theta}'$ span the same set of $M$ discrete states accessible under collective rotation of $\mathbf{f}$, their conditional partition functions coincide ($Z(\boldsymbol{\theta}', \mathbf{f}) = Z(\boldsymbol{\theta}, \mathbf{f})$), and the transition satisfies detailed balance:
\begin{equation}
\label{eq:s20}
\begin{gathered}
p_k = \frac{\exp\!\bigl[-E(\phi_k)/T\bigr]}{Z(\boldsymbol{\theta}, \mathbf{f})}, \\
\pi(\boldsymbol{\theta})\,P_{\mathrm{block}}(\boldsymbol{\theta} \to \boldsymbol{\theta}' \mid \mathbf{f}) = \frac{\exp\!\bigl[-(\mathcal{H}(\boldsymbol{\theta}) + \mathcal{H}(\boldsymbol{\theta}'))/T\bigr]}{Z\,Z(\boldsymbol{\theta}, \mathbf{f})} = \pi(\boldsymbol{\theta}')\,P_{\mathrm{block}}(\boldsymbol{\theta}' \to \boldsymbol{\theta} \mid \mathbf{f}).
\end{gathered}
\end{equation}
Conditional Gibbs (heat-bath) sampling therefore leaves $\pi(\boldsymbol{\theta})$ invariant without rejection~\scite{geman1984}.

To cross winding-number barriers, the phase-slip channel chooses a random plaquette center $(c_x, c_y)$ and topological charge $\sigma \in \{+1, -1\}$ with equal probability, adding a quantized $\pm 2\pi$ vortex phase increment (Supplementary Fig.~\ref{fig:s4}\figpanel{b}):
\begin{equation}
\label{eq:s21}
\delta c_i = \roundop\!\left[\frac{M}{2\pi}\,\sigma\atantwo(y_i - c_y, x_i - c_x)\right], \qquad \delta\theta_i = \frac{2\pi}{M}\,\delta c_i.
\end{equation}
On the discrete phase levels, $(\mathbf{c} + \delta\mathbf{c}) + (-\delta\mathbf{c}) = \mathbf{c} \pmod{M}$ guarantees symmetric proposal probabilities ($g(\boldsymbol{\theta} \to \boldsymbol{\theta}') = g(\boldsymbol{\theta}' \to \boldsymbol{\theta})$). In the limit of exact energy evaluation ($\Delta E_{\mathrm{opt}} = \Delta\mathcal{H}$), combined with the Metropolis acceptance rule $A(\boldsymbol{\theta} \to \boldsymbol{\theta}') = \min\{1, \exp(-\Delta\mathcal{H}/T)\}$~\scite{metropolis1953}, $P_{\mathrm{slip}}$ satisfies detailed balance for $\pi(\boldsymbol{\theta})$. Because both kernels satisfy detailed balance for $\pi(\boldsymbol{\theta})$, the probabilistic mixture $P_{\mathrm{QHPS}} = p_{\mathrm{B}} P_{\mathrm{block}} + p_{\mathrm{V}} P_{\mathrm{slip}}$ ($p_{\mathrm{B}} = 0.75$, $p_{\mathrm{V}} = 0.25$) also obeys detailed balance~\scite{tierney1994}:
\begin{equation}
\label{eq:s22}
\begin{gathered}
\pi(\boldsymbol{\theta})\,P_{\mathrm{slip}}(\boldsymbol{\theta} \to \boldsymbol{\theta}') = \pi(\boldsymbol{\theta}')\,P_{\mathrm{slip}}(\boldsymbol{\theta}' \to \boldsymbol{\theta}), \\
P_{\mathrm{QHPS}} = p_{\mathrm{B}} P_{\mathrm{block}} + p_{\mathrm{V}} P_{\mathrm{slip}} \;\Longrightarrow\; \pi(\boldsymbol{\theta})\,P_{\mathrm{QHPS}}(\boldsymbol{\theta} \to \boldsymbol{\theta}') = \pi(\boldsymbol{\theta}')\,P_{\mathrm{QHPS}}(\boldsymbol{\theta}' \to \boldsymbol{\theta}).
\end{gathered}
\end{equation}

Along a representative zero-field run ($D/J = \tan(\pi/5)$, $h = 0$), enlarging subblocks from $\ell = 1$ to $\ell = 16$ increases the median energy swing by $\sim 13\times$. Four-point harmonic reconstructions match exact theory and independent check points (Supplementary Fig.~\ref{fig:s4}\figpanel{c}), reaching $R^2 = 0.9973$ and $\mathrm{RMSE} = 1.18\,J$ across all six block sizes ($n = 76$ check points; Supplementary Fig.~\ref{fig:s4}\figpanel{d}).

The detailed-balance derivation assumes exact Hamiltonian evaluations. In the experimental implementation, residual optical readout noise may introduce deviations from the ideal transition probabilities. The multiscale quadrature reconstruction mitigates these deviations by enhancing the energy modulation amplitude and reducing the uncertainty of the reconstructed conditional energy landscape. The fidelity of the resulting thermal sampling is experimentally assessed through local equilibrium statistics and global effective-temperature measurements (main text, Fig.~\ref{fig:fig2}\figpanel{c,d}).

\subsection{Phase-slip ablation}
\label{sec:s5_ablation}

\begin{figure}[!htbp]
\centering
\includegraphics[width=0.72\textwidth,trim=5pt 11pt 0pt 5pt,clip]{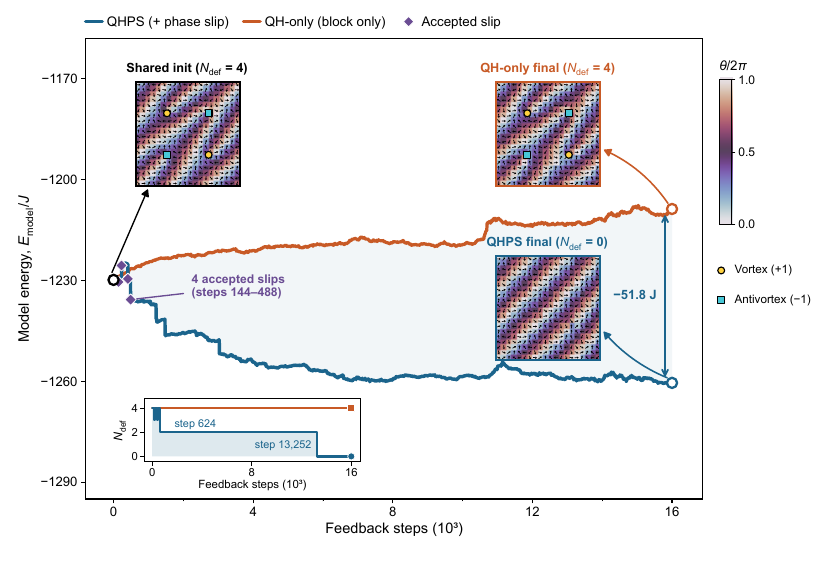}
\caption{\textbf{Phase-slip ablation starting from a four-vortex state.} Model energy $E_{\mathrm{model}}/J$ versus feedback steps for full QHPS (blue) and block heat-bath updates alone (QH-only, orange), initialized from the same four-vortex state (top-left inset, $N_{\mathrm{def}} = 4$). Purple diamonds mark accepted phase slips. Middle-right and top-right insets show the final spin configurations for QHPS ($N_{\mathrm{def}} = 0$) and QH-only ($N_{\mathrm{def}} = 4$); the bottom-left inset tracks the defect count $N_{\mathrm{def}}$ (evaluated on the gauge-transformed phase $\tilde{\theta}_i = \theta_i - \mathbf{q}_0\cdot\mathbf{r}_i$).}
\label{fig:s5}
\end{figure}

We tested the phase-slip channel at zero field ($D/J = \tan(3\pi/10)$, $T_s/J = 0.05$) from a shared state initialized with four vortices ($E_0 = -1229.8\,J$). One run used full QHPS ($p_{\mathrm{V}} = 0.25$); the control run used square-subblock heat-bath updates alone (QH-only, $p_{\mathrm{V}} = 0$) for the same budget of $16{,}000$ feedback steps. In the QHPS run, four phase slips were accepted between steps $144$ and $488$ (Supplementary Fig.~\ref{fig:s5}). Block updates then annihilated the two vortex pairs at steps $624$ and $13{,}252$, and the lattice relaxed to a defect-free three-period helix ($E_{\mathrm{final}} = -1260.5\,J$). Without phase slips, all four initial vortices remained pinned through step $16{,}000$ ($E_{\mathrm{final}} = -1208.7\,J$).

\clearpage
\subsection{Zero-field helical spectra and convergence}
\label{sec:s5_conv}

For uniform isotropic nearest-neighbor couplings at zero field ($J > 0$, $D_x = D_y = D$), substituting the ideal single-wavevector helix $\theta(n_x, n_y) = q_{0x} n_x a + q_{0y} n_y a + \theta_0$ ($q_{0x}a = q_{0y}a = \atantwo(D, J)$) into Eq.~\eqref{eq:s1} yields the finite-size analytical power spectrum:
\begin{equation}
\label{eq:s23}
P_+^{\mathrm{th}}(\mathbf{q}) = \left[\frac{\sin\!\bigl(\tfrac{1}{2}N_x(q_x - q_{0x})a\bigr)}{N_x\sin\!\bigl(\tfrac{1}{2}(q_x - q_{0x})a\bigr)}\right]^2 \left[\frac{\sin\!\bigl(\tfrac{1}{2}N_y(q_y - q_{0y})a\bigr)}{N_y\sin\!\bigl(\tfrac{1}{2}(q_y - q_{0y})a\bigr)}\right]^2.
\end{equation}
Along the diagonal $q_x = q_y = q$ ($N_x = N_y = 20$, $q_{0x} = q_{0y} = q_0$), Eq.~\eqref{eq:s23} reduces to the parameter-free curve plotted in Fig.~\ref{fig:fig3}\figpanel{c} of the main text:
\begin{equation}
\label{eq:s24}
P_+^{\mathrm{th}}(q, q) = \left[\frac{\sin\!\bigl(10(q - q_0)a\bigr)}{20\sin\!\bigl(\tfrac{1}{2}(q - q_0)a\bigr)}\right]^4.
\end{equation}

\begin{figure}[!htbp]
\centering
\includegraphics[width=0.76\textwidth,trim=4pt 8pt 10pt 4pt,clip]{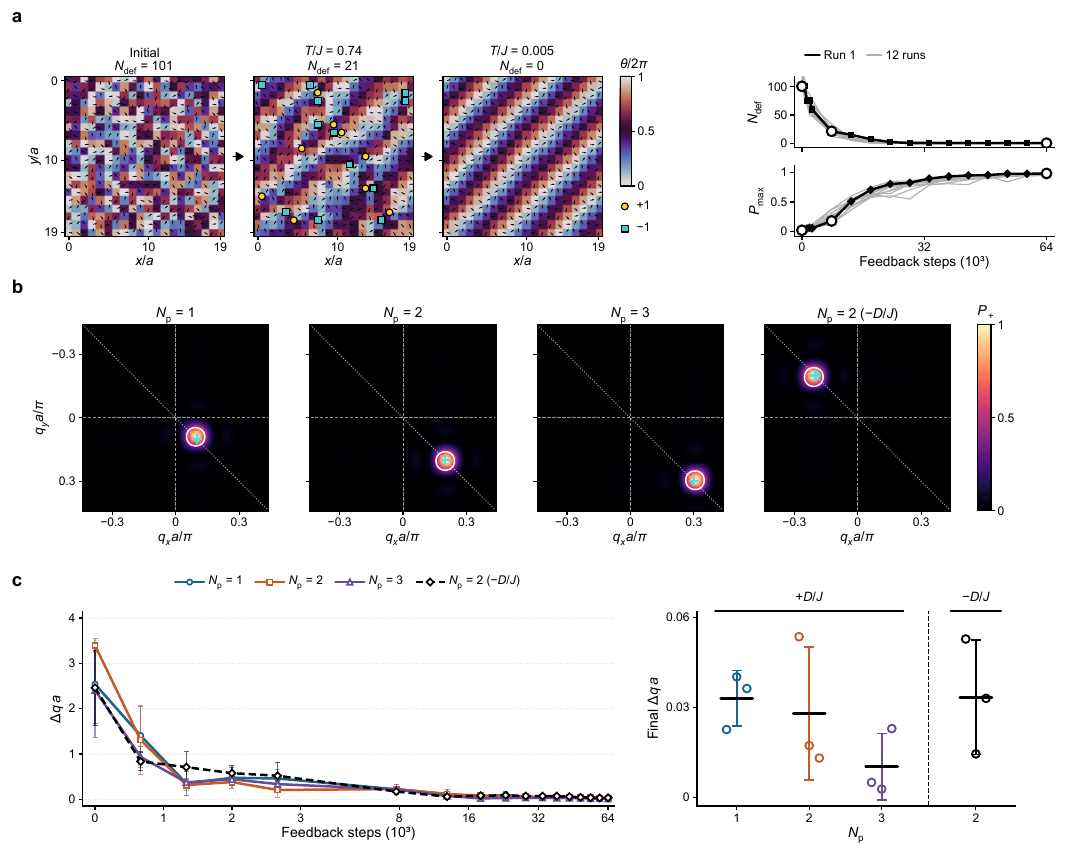}
\caption{\textbf{Zero-field chiral-helix nucleation, two-dimensional power spectra, and convergence statistics.} \figpanel{a}, Real-space snapshots of a representative run ($N_{\mathrm{p}} = 3$) at initial, intermediate, and final temperatures (yellow circles, $+1$ vortices; cyan squares, $-1$ antivortices), plus $N_{\mathrm{def}}$ and $P_{\max}$ trajectories across all $12$ runs. \figpanel{b}, Representative final power spectra $P_+(\mathbf{q})$ across the four coupling groups (cyan crosses, theoretical $\mathbf{q}_0$; white lines, $P_+ = 0.5$ contours). \figpanel{c}, Evolution of $\Delta q\,a$ across the four coupling groups (left; mean $\pm\ \mathrm{s.d.}$, $n = 3$ per group; horizontal axis linear up to $3{,}000$ steps and logarithmic above) and final distributions at $64{,}000$ steps (right).}
\label{fig:s6}
\end{figure}

Supplementary Fig.~\ref{fig:s6} summarizes zero-field annealing trajectories and convergence statistics across the four coupling settings ($N_{\mathrm{p}} = 1, 2, 3$ and reversed-handedness $N_{\mathrm{p}} = 2$, $n = 3$ each). All $12$ runs eliminate topological defects ($N_{\mathrm{def}} = 0$; Supplementary Fig.~\ref{fig:s6}\figpanel{a}) and lock onto single spectral peaks at $\mathbf{q}_0$ (Supplementary Fig.~\ref{fig:s6}\figpanel{b}). Group-averaged wavevector deviations stay within $\Delta q\,a = 0.010\text{--}0.033$, with group-averaged peak coherence $P_{\max} > 0.96$ ($0.95\text{--}0.99$ across individual runs; Supplementary Fig.~\ref{fig:s6}\figpanel{c}).

\clearpage
\supnote{sec:s6}{Nonzero Loop Flux and Chirality Reversal}

Introducing nearest-neighbor complex couplings $(J_1, D_1)$ and axial next-nearest-neighbor complex couplings $(J_2, D_2)$ (spacing $2a$) along $x$, while keeping nearest-neighbor exchange $J_1$ along $y$, gives the gauge-potential Hamiltonian
\begin{equation}
\label{eq:s25}
\begin{gathered}
\mathcal{H} = -\sum_{i}\Bigl[K_1\cos(\theta_{i+\hat{\mathbf{e}}_x} - \theta_i - A_1) + K_2\cos(\theta_{i+2\hat{\mathbf{e}}_x} - \theta_i - A_2) + J_1\cos(\theta_{i+\hat{\mathbf{e}}_y} - \theta_i)\Bigr], \\
K_r = \sqrt{J_r^2 + D_r^2}, \qquad A_r = \atantwo(D_r, J_r) \in (-\pi, \pi], \qquad r \in \{1, 2\},
\end{gathered}
\end{equation}
where the four-quadrant arctangent fixes the gauge branch uniquely for $J_2 < 0$. As noted in the main text, each triangular plaquette $i \to i+\hat{\mathbf{e}}_x \to i+2\hat{\mathbf{e}}_x \to i$ encloses gauge flux $\Phi_\triangle = \wrap(2A_1 - A_2)$. Because phase differences around any closed loop sum to $0 \pmod{2\pi}$, deviations of the three bond angles from their preferred twists $A_r$ sum to $-\Phi_\triangle \pmod{2\pi}$, generating irreducible geometric frustration~\scite{villain1977} that coexists with vortex-free final states ($N_{\mathrm{def}} = 0$).

Expanding the bulk dispersion $\varepsilon_x(q_x)$ from Eq.~\eqref{eq:main5} of the main text at long wavelengths ($q_x a \ll 1$) gives
\begin{equation}
\label{eq:s26}
\varepsilon_x(q_x) = -(J_1 + J_2) - (D_1 + 2D_2)\,(q_x a) + \frac{1}{2}(J_1 + 4J_2)\,(q_x a)^2 + O\!\left((q_x a)^3\right).
\end{equation}
Setting the effective chiral bias $D_{\mathrm{eff}} = D_1 + 2D_2 = 0$ and comparing mirror helices at $\pm q_x$ yields the continuous chirality-reversal threshold and the energy-reversal criterion:
\begin{equation}
\label{eq:s27}
D_{2\mathrm{c}} = -\frac{D_1}{2}, \qquad \varepsilon_x(q_x) - \varepsilon_x(-q_x) = -2\sin(q_x a)\bigl[D_1 + 2D_2\cos(q_x a)\bigr].
\end{equation}
When $J_{\mathrm{eff}} = J_1 + 4J_2 > 0$, tuning $D_2$ below $D_{2\mathrm{c}} = -D_1/2$ shifts the global dispersion minimum continuously across $q_x = 0$ from positive to negative wavevectors, reversing the helical chirality even at fixed $D_1 > 0$. Choosing $J_2/J_1 = -0.20$ preserves $J_{\mathrm{eff}}/J_1 = +0.20 > 0$ (avoiding pure-exchange degeneracy~\scite{villain1959}) while cutting the long-wavelength spin stiffness fivefold to widen both the wavevector shift and the energy contrast. For fixed finite-wavevector mirror helices at $\pm q_x$, Eq.~\eqref{eq:s27} gives the wavevector-dependent threshold $D_{2\mathrm{c}}(q_x) = -D_1/\bigl[2\cos(q_x a)\bigr]$.

\supnote{sec:s7}{Directional Locking under an In-Plane Vector Field}

\begin{figure}[!htb]
\centering
\includegraphics[width=0.78\textwidth,trim=30pt 7pt 32pt 4pt,clip]{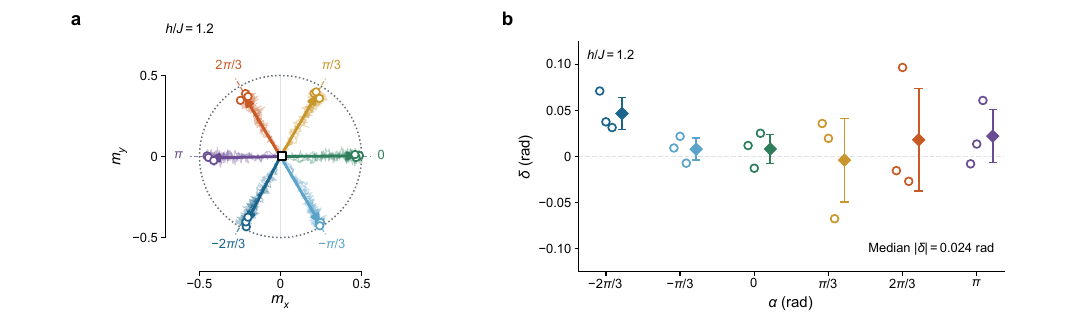}
\caption{\textbf{Six-direction magnetization locking at $h/J = 1.2$ and $D/J = \tan(\pi/5)$.} \figpanel{a}, Complex magnetization trajectories $(m_x, m_y)$ across six field angles ($n = 3$ per angle; black square, initial state; open circles, final states; arrows, group means; dotted circle, radius $0.5$). \figpanel{b}, Final angular deviations $\delta = \wrap(\psi_m - \alpha)$ across the six directions (open circles, individual runs; diamonds and error bars, circular mean $\pm$ circular s.d.).}
\label{fig:s7}
\end{figure}

To verify angular control of the in-plane vector field, we started from the same defect-free two-period helix at $D/J = \tan(\pi/5)$ and applied $h/J = 1.2$ along six uniformly spaced angles $\alpha \in \{-2\pi/3, -\pi/3, 0, \pi/3, 2\pi/3, \pi\}$. Each direction ran for $4{,}800$ feedback steps across $n = 3$ independent runs (Supplementary Fig.~\ref{fig:s7}). All trajectories remained in a vortex-free two-soliton state ($N_{\mathrm{def}} = 0$, $m_\parallel \approx 0.41\text{--}0.49$) and polarized smoothly toward the programmed direction (Supplementary Fig.~\ref{fig:s7}\figpanel{a}), reaching a median absolute angular deviation of $0.024\ \mathrm{rad}$ (Supplementary Fig.~\ref{fig:s7}\figpanel{b}).

\supnote{sec:s8}{Sine--Gordon Soliton Theory and Strong-Field Unwinding}

\subsection{Coplanar sine--Gordon soliton model}
\label{sec:s8_sg}

The two-dimensional isotropic nearest-neighbor chiral XY Hamiltonian under an in-plane Zeeman field is
\begin{equation}
\label{eq:s28}
\mathcal{H} = -\sum_{i}\Bigl[K\cos(\Delta_x\theta_i - A) + K\cos(\Delta_y\theta_i - A)\Bigr] - h\sum_{i}\cos(\theta_i - \alpha).
\end{equation}
At $D/J = \tan(\pi/5)$ ($A = \pi/5$, $K = J/\cos(\pi/5) \approx 1.236\,J$), the zero-field helix propagates along the diagonal $\xi = (x + y)/\sqrt{2}$ with wavevector $q_0 = \sqrt{2}\,A/a$. Assuming uniformity along the stripes and slow variation along $\xi$ ($\Delta_x\theta = \Delta_y\theta \approx \frac{a}{\sqrt{2}}\,\partial_\xi\theta$ with $a = 1$), quadratic expansion yields the continuum free energy in the main text; for $\varphi(\xi) = \theta(\xi) - \alpha$, the linear term $-Kq_0\partial_\xi\varphi$ is a total derivative that drops out of the bulk Euler--Lagrange equation, giving Eq.~\eqref{eq:main6} of the main text.

An isolated $2\pi$ soliton becomes thermodynamically favorable below the bulk critical field~\sciterange{dzy1965}{togawa2016_si}:
\begin{equation}
\label{eq:s29}
h_{\mathrm{c}} = \frac{\pi^2}{16}\,K\,(q_0 a)^2 \approx 0.602\,J.
\end{equation}
In our stepped-field ramp, strict coplanarity ($S_z = 0$) and the bulk phase-slip barrier keep the lattice kinetically stabilized on the vortex-free two-soliton metastable branch ($C > h$) up to $h = 1.2\,J \approx 2h_{\mathrm{c}}$. Because the solitons run diagonally, the perpendicular period $\Lambda_\xi$ and the $x$-axis period $\Lambda_x = L_x / N_{\mathrm{turn}}$ (with $L_x = (N_x - 1)a$) satisfy $\Lambda_\xi = \Lambda_x / \sqrt{2}$. From the one-dimensional sine--Gordon soliton-lattice period relation~\scitepair{togawa2012_si}{togawa2016_si}, the elliptic modulus $k_{\mathrm{e}} = \sqrt{2h/(C + h)} \in (0, 1)$ obeys
\begin{equation}
\label{eq:s30}
2 k_{\mathrm{e}}\,\mathcal{K}(k_{\mathrm{e}}) = \frac{L_x}{N_{\mathrm{turn}}\,a}\sqrt{\frac{h}{2K}},
\end{equation}
where $\mathcal{K}(k_{\mathrm{e}})$ is the complete elliptic integral of the first kind. Substituting the measured $N_{\mathrm{turn}}$ determines $k_{\mathrm{e}}$ and $C$ uniquely and yields the parameter-free curves $m_\parallel^{\mathrm{SG}}(h)$ and $f_\parallel^{\mathrm{SG}}(h)$ in Fig.~\ref{fig:fig5}\figpanel{c} (top) of the main text.

At the microscopic scale, substituting $\Delta\theta \approx \frac{1}{\sqrt{2}}\partial_\xi\varphi$ into the first integral in Eq.~\eqref{eq:main6} of the main text gives the local nearest-neighbor phase gradient:
\begin{equation}
\label{eq:s31}
\Delta\theta(\varphi) = \sqrt{\frac{C - h\cos\varphi}{K}}.
\end{equation}
Averaging over the antiparallel core ($\lvert\varphi\rvert \ge 7\pi/8$) and field-aligned plateau ($\lvert\varphi\rvert \le \pi/8$) sectors reproduces the gradient contrast in Fig.~\ref{fig:fig5}\figpanel{c} (bottom) of the main text without fitting parameters. At $h/J = 1.2$, the measured core gradient rises to $\sim 1.34\ \mathrm{rad}$ (theory $1.39\ \mathrm{rad}$), while the plateau gradient drops to $\sim 0.18\ \mathrm{rad}$ (theory $0.16\ \mathrm{rad}$).

\subsection{Strong-field vortex-mediated unwinding}
\label{sec:s8_unwind}

\begin{figure}[!htb]
\centering
\includegraphics[width=0.63\textwidth,trim=4pt 9pt 32pt 5pt,clip]{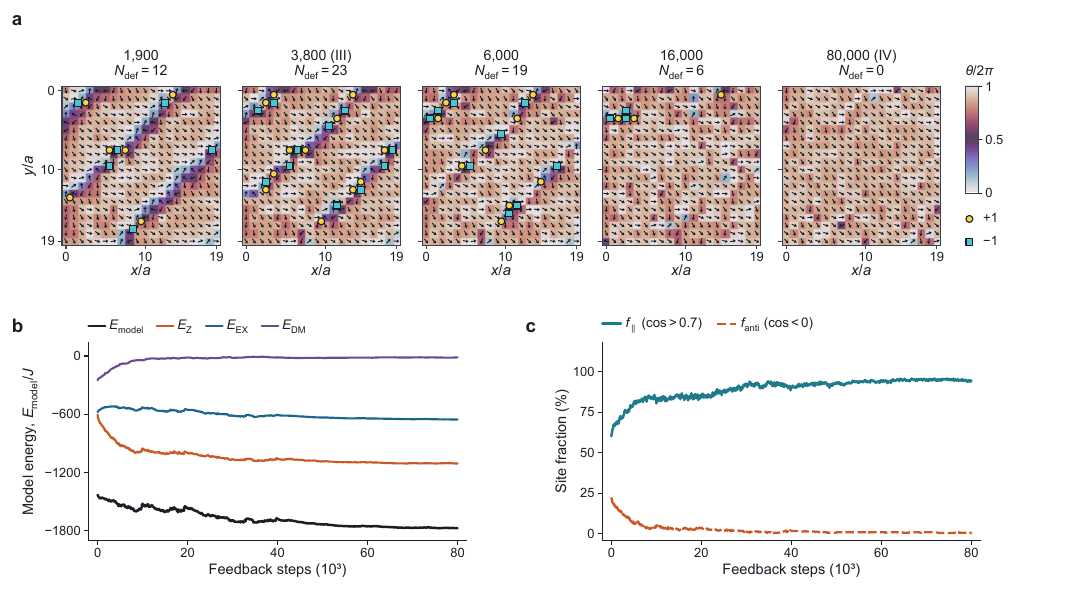}
\caption{\textbf{Vortex-mediated unwinding and energy evolution at $h/J = 3$ starting from state~\statebold{II}.} \figpanel{a}, Real-space snapshots at five feedback steps after applying $h/J = 3$ ($\alpha = -\pi/4$) to state~\statebold{II} (yellow circles, $+1$ vortices; cyan squares, $-1$ antivortices). \figpanel{b}, Model energy $E_{\mathrm{model}}/J$ and its components versus feedback steps. \figpanel{c}, Evolution of field-aligned ($f_\parallel$, $\cos(\theta - \alpha) > 0.7$) and antiparallel ($f_{\mathrm{anti}}$, $\cos(\theta - \alpha) < 0$) spin fractions.}
\label{fig:s8}
\end{figure}

Because strict coplanarity ($S_z = 0$) suppresses out-of-plane unwinding, strong-field relaxation at $h/J = 3$ overcomes the bulk discrete-lattice phase-slip barrier and proceeds by nucleating vortex--antivortex pairs rather than continuous out-of-plane rotation (Supplementary Fig.~\ref{fig:s8})~\scitepair{kt1973}{mermin1979}. Applying $h/J = 3$ to the two-period soliton state~\statebold{II} ($m_\parallel = 0.504$, $N_{\mathrm{turn}} = 1.66$ turns) produces a Zeeman energy drop that overcomes the DM cost (Supplementary Fig.~\ref{fig:s8}\figpanel{b}), pinching off the soliton lines into state~\statebold{III} with peak defect count $N_{\mathrm{def}} = 23$ and $N_{\mathrm{turn}} = 0.88$ turns (Fig.~\ref{fig:fig5}\figpanel{d} of the main text and Supplementary Fig.~\ref{fig:s8}\figpanel{a}). Once all defects annihilate ($N_{\mathrm{def}} \to 0$), the antiparallel fraction $f_{\mathrm{anti}}$ falls from $22.5\%$ to $0.25\%$ and the aligned fraction $f_\parallel$ reaches $94.3\%$ in the field-polarized final state~\statebold{IV} ($m_\parallel = 0.923$; Supplementary Fig.~\ref{fig:s8}\figpanel{a,c}).

\clearpage
\begin{center}
\rule{0.35\textwidth}{0.5pt}
\end{center}
\vspace{-0.4em}
\section*{Supplementary References}
\begin{sireferences}
\sibibitem{zhou2026} H. Zhou, M. Wang, Q. Luo, H. Li, Y. Xiao, X. Tang, Y. Qin, L. Wu, and G. Xu, In situ differentiable complex-field calibration for high-fidelity Hamiltonian evaluation in spatial photonic Ising machines, Phys. Rev. Appl. \textbf{26}, 034077 (2026).
\sibibitem{kt1973} J. M. Kosterlitz and D. J. Thouless, Ordering, metastability and phase transitions in two-dimensional systems, J. Phys. C: Solid State Phys. \textbf{6}, 1181 (1973).
\sibibitem{mardia2000} K. V. Mardia and P. E. Jupp, \textit{Directional Statistics} (Wiley, New York, 2000).
\sibibitem{goodman2017} J. W. Goodman, \textit{Introduction to Fourier Optics}, 4th ed. (W. H. Freeman, New York, 2017).
\sibibitem{luo2023_si} L. Luo, Z. Mi, J. Huang, and Z. Ruan, Wavelength-division multiplexing optical Ising simulator enabling fully programmable spin couplings and external magnetic fields, Sci. Adv. \textbf{9}, eadg6238 (2023).
\sibibitem{sakabe2023_si} T. Sakabe, S. Shimomura, Y. Ogura, K.-i. Okubo, H. Yamashita, H. Suzuki, and J. Tanida, Spatial-photonic Ising machine by space-division multiplexing with physically tunable coefficients of a multi-component model, Opt. Express \textbf{31}, 44127 (2023).
\sibibitem{geman1984} S. Geman and D. Geman, Stochastic relaxation, Gibbs distributions, and the Bayesian restoration of images, IEEE Trans. Pattern Anal. Mach. Intell. \textbf{PAMI-6}, 721 (1984).
\sibibitem{metropolis1953} N. Metropolis, A. W. Rosenbluth, M. N. Rosenbluth, A. H. Teller, and E. Teller, Equation of state calculations by fast computing machines, J. Chem. Phys. \textbf{21}, 1087 (1953).
\sibibitem{tierney1994} L. Tierney, Markov chains for exploring posterior distributions, Ann. Stat. \textbf{22}, 1701 (1994).
\sibibitem{villain1977} J. Villain, Spin glass with non-random interactions, J. Phys. C: Solid State Phys. \textbf{10}, 1717 (1977).
\sibibitem{villain1959} J. Villain, La structure des substances magn\'etiques, J. Phys. Chem. Solids \textbf{11}, 303 (1959).
\sibibitem{dzy1965} I. E. Dzyaloshinskii, Theory of helicoidal structures in antiferromagnets. III, Sov. Phys. JETP \textbf{20}, 665 (1965), orig. \textit{Zh. Eksp. Teor. Fiz.} \textbf{47}, 992--1004 (1964).
\sibibitem{togawa2012_si} Y. Togawa, T. Koyama, K. Takayanagi, S. Mori, Y. Kousaka, J. Akimitsu, S. Nishihara, K. Inoue, A. S. Ovchinnikov, and J. Kishine, Chiral magnetic soliton lattice on a chiral helimagnet, Phys. Rev. Lett. \textbf{108}, 107202 (2012).
\sibibitem{togawa2016_si} Y. Togawa, Y. Kousaka, K. Inoue, and J. Kishine, Symmetry, structure, and dynamics of monoaxial chiral magnets, J. Phys. Soc. Jpn. \textbf{85}, 112001 (2016).
\sibibitem{mermin1979} N. D. Mermin, The topological theory of defects in ordered media, Rev. Mod. Phys. \textbf{51}, 591 (1979).
\end{sireferences}

\end{document}